\documentclass[12pt]{article}
\usepackage[margin=1.25in]{geometry}
\usepackage{amsmath,amssymb,amsthm}
\usepackage{booktabs,enumitem,microtype,setspace}
\usepackage[authoryear,round,semicolon]{natbib}
\setcitestyle{aysep={}}
\usepackage[colorlinks=true,linkcolor=blue,citecolor=blue,urlcolor=blue]{hyperref}
\newcommand{\CC}{\mathbb C}
\newcommand{\RR}{\mathbb R}
\newcommand{\FF}{\mathcal F}
\newcommand{\DD}{\mathcal S}
\DeclareMathOperator{\Span}{span}
\DeclareMathOperator{\diag}{diag}
\DeclareMathOperator{\rank}{rank}
\newtheorem{theorem}{Theorem}
\newtheorem{proposition}{Proposition}
\newtheorem{lemma}{Lemma}
\newtheorem{corollary}{Corollary}
\theoremstyle{definition}
\newtheorem{definition}{Definition}
\newtheorem{example}{Example}
\newtheorem{remark}{Remark}
\begin{document}

\title{Generic Identification of Finite Luce Mixtures from Menu Variation}

\author{Elchin Suleymanov\thanks{Department of Economics, Mitch Daniels School of Business, Purdue University, West Lafayette, Indiana, USA. Email: \href{mailto:esuleyma@purdue.edu}{\texttt{esuleyma@purdue.edu}}.}}

\date{December 15, 2026}

\maketitle

\begin{abstract}
This paper studies the identification of finite mixtures of Luce rules from aggregate choice data. I consider a population of agents that consists of finitely many types with unknown utilities and unknown weights. An analyst observes only the aggregate choice probabilities of this population on a collection of menus. I show that, as long as the number of alternatives is large enough relative to the number of types, the model is identified for generic utilities and every strictly positive weight vector. The proof is constructive and provides a procedure that recovers the utilities and the weights from the data.

\bigskip


\end{abstract}

\thispagestyle{empty}
\clearpage
\setcounter{page}{1}

\section{Introduction}

Consider aggregate choice data generated by a population of agents with heterogeneous preferences. Suppose an analyst observes how frequently each alternative is chosen from different menus, but not who makes each choice. A central question in this setting is whether the preferences in the population and their shares can be recovered from such data. Within the general class of random utility models, the answer is negative, since the distribution over preferences is not uniquely identified in general \citep{fishburn1998stochastic}. This paper studies the same question within a subclass of random utility models in which every type follows the Luce rule \citep{luce1959individual}, so that the aggregate choices are described by a finite mixture of Luce rules.

A finite mixture of Luce rules is a mixed logit model with finite support, which is one of the most widely used models of preference heterogeneity in discrete choice \citep{cardell1980measuring,mcfadden2000mixed}. In the applied literature, this model is known as the random coefficients logit, in which the utilities depend on observed product characteristics through coefficients that vary across agents. The identification of this model relies on sufficiently rich variation in the product characteristics \citep{fox2012random}. In contrast, this paper considers an abstract domain in which the alternatives have no observed characteristics and the only source of variation is the menu from which the choices are made. In this domain, the identification problem has been studied mainly in the statistics and computer science literatures, and the existing results mostly concern the case of two types. The main goal of this paper is to extend these results to an arbitrary finite number of types.

The setup in this paper is as follows. There is a finite set of \(N\) alternatives and a population that consists of \(K\) types. Type \(k\) has a utility function \(u_k\) and makes up a share \(\alpha_k\) of the population, which I refer to as the weight of type \(k\). An analyst observes the stochastic choice function \(\rho\) of the population on a collection of menus, where
\[
 \rho(a,S)=\sum_{k=1}^K\alpha_k\,\frac{u_k(a)}{\sum_{b\in S}u_k(b)}
\]
is the probability that alternative \(a\) is chosen from the menu \(S\). The analyst observes neither the type of an agent nor how the choices of the same agent are related across different menus. The number of types is assumed to be known, but the utility functions and the weights are not. The goal of the analyst is to recover the utility function and the weight of every type from the observed choice probabilities. Identification is understood up to multiplying a utility function by a positive constant and relabeling the types, since these operations do not change any choice probability.

The main result of the paper, Theorem~\ref{thm:identification}, shows that, as long as the number of alternatives is large enough relative to the number of types, the model is identified for generic utilities and every strictly positive weight vector, and this can be done using observations from only a small collection of menus. Here, generic means that identification is possible outside the zero set of a nonzero polynomial in the utilities. Since such a set has measure zero, the model is identified outside a measure zero set of utilities.

The domain is assumed to have the following structure. Fix a set of \(K\) alternatives, called the base, and a disjoint set of alternatives, called the pool. The base and the pool need not contain all the alternatives. Every menu in the domain consists of the base together with some other alternatives, and only the choice probabilities of the base alternatives are used. The domain includes the base itself and all menus in which a single other alternative is added to the base, which are called singleton augmentations. In addition, it includes some nonsingleton augmentations, in which two or more pool alternatives are added to the base. The condition in Theorem~\ref{thm:identification} requires the domain to include at least \(K\) nonsingleton augmentations. For example, consider the simplest design, in which every nonsingleton augmentation adds a pair of pool alternatives. This requires the pool to have enough alternatives to form \(K\) distinct pairs. With exactly \(K\) such pairs, the domain has \(N+1\) menus, and the largest menu has \(K+2\) alternatives. When there are three types, the model is generically identified with six alternatives from seven menus that have at most five alternatives each. Since the utilities and the weights are recovered, the choice probabilities on these seven menus can then be used to predict the aggregate choice probabilities on every other menu.

The intuition behind the result is as follows. Define the menu utility of a type as the sum of its utilities for the alternatives in the menu. By the Luce rule, the choice probability of a base alternative on a menu is a linear combination of the reciprocals of the menu utilities across types, with coefficients that do not depend on the menu. Hence, as the menu varies, the observed choice probabilities of the \(K\) base alternatives are linear combinations of \(K\) unobserved vectors, one for each type, that list the reciprocals of the menu utilities of that type. For generic utilities, the data then reveal the subspace spanned by these \(K\) vectors, but not the vectors themselves. To find the vectors, note that menu utilities are additive in the alternatives. Therefore, for each type, the reciprocal of the menu utility of a nonsingleton augmentation is determined by the reciprocals for the base and for the corresponding singleton augmentations. Each nonsingleton augmentation in the domain thus gives one equation that the vector of every type must satisfy. A vector in a \(K\)-dimensional subspace has \(K-1\) unknown coefficients after normalization. With at least \(K\) nonsingleton augmentations, there are more equations than unknowns, and I show that, for generic utilities, the only solutions are the vectors of the \(K\) types. Once these vectors are found, the utilities and the weights of the types are recovered directly.

Proposition~\ref{prop:separation}, which is the main step of the proof, shows that, for generic utilities, the observed data allow us to separate the true types from any spurious types. Its proof uses tools from algebraic geometry. The proof of the main result is constructive. In Section~\ref{sec:recovery}, I describe a procedure that recovers the utilities and the weights from the data and illustrate it in an example with three types.

The paper also provides three additional results. First, Proposition~\ref{prop:sharp} shows that the condition in the main result cannot be weakened in general. With at most \(K-2\) nonsingleton augmentations, the model is not identified for almost all utilities and weights, and with \(K-1\) nonsingleton augmentations, there are domains for which the model is not identified on an open set of utilities and weights. Second, Proposition~\ref{prop:rank} shows that, when the number of types is not known, it can be partially inferred from the rank of a matrix of observed choice probabilities. Third, Corollary~\ref{cor:tradeoff} shows that using menus with more pool alternatives reduces the number of alternatives needed for identification. While the simplest design, which uses only pairs of pool alternatives, requires the number of alternatives to exceed the number of types by an amount that grows in proportion to \(\sqrt K\), at most \(\lceil\log_2K\rceil+2\) additional alternatives are needed when larger menus are used.

\subsection{Related Literature}

This paper contributes to the literature on identification in stochastic choice, in particular for mixed logit models. \citet{mcfadden2000mixed} show that any choice model derived from random utility maximization can be approximated by a mixed logit model, and \citet{saito2018axiomatizations} provides axiomatic foundations. \citet{fox2012random} show that the distribution of random coefficients in the mixed logit model is identified under sufficiently rich variation in product characteristics. The domain in this paper has no product characteristics, and identification relies on menu variation only.

For the case of two types, there are several identification results that rely on menu variation. \citet{chierichetti2018learning} provide identification results for mixtures of two types with equal weights. \citet{zhao2019structured} and \citet{tang2020learning} provide identification results for an arbitrary weight. \citet{zhang2022identifiability} establish generic identification from choices on pairs alone and from choices on menus with three alternatives alone. \citet{suleymanov2026alignment} provides an alternative constructive procedure for the identification of two types. The approach in this paper builds on the one developed there. To the best of my knowledge, there are no prior identification results for three or more types that use only choice probabilities on menus.

\citet{hu2022thesis} studies learning the parameters of a Luce mixture with \(K\) types from choices on menus. The thesis assumes that the model is identified when the number of alternatives is large enough and conjectures that the smallest such number is a polynomial function of \(K\). The results in this paper show that, for generic identification, this number grows at most linearly in \(K\). In particular, \(K+\lceil\log_2K\rceil+2\) alternatives suffice.

The main result of this paper establishes identification for generic utilities. Identification for all utilities is not possible in general. \citet{zhao2016learning} show that, when there are at most \(2K-1\) alternatives, there are mixtures of \(K\) types that are not identified even if the analyst observes the distribution over the rankings of all alternatives, which is much richer than the choice probabilities on menus. \citet{zhao2019structured} show that, for any number of alternatives, there are mixtures of \(K\) types that are not identified from the choice probabilities on all menus with at most \(2K-1\) alternatives. The simplest design in this paper, which uses only pairs of pool alternatives, has menus with at most \(K+2\) alternatives. Since \(K+2\le2K-1\) for \(K\ge3\), generic identification is the strongest result that can be obtained in this design.

Other papers obtain identification results by using richer data. \citet{zhao2016learning} establish generic identification from the distribution over rankings when the number of alternatives is large enough. Several papers assume that the analyst observes repeated choices of the same individuals. \citet{allman2009identifiability} provide conditions under which finite mixtures are generically identified in this setting. \citet{oh2014learning} and \citet{hu2022learning,hu2025learning} use such data to study learning the parameters of Luce mixtures, and \citet{grun2008identifiability} study identification when the choice probabilities also depend on observed covariates. In contrast, the analyst in this paper observes only the aggregate choice probabilities on each menu.

Within decision theory, \citet{turansick2022identification} studies identification in the random utility model without the Luce mixture structure imposed here. \citet{dardanoni2023mixture} show that the distributions of preferences and of cognitive types in a population can be identified from the joint distribution of choices across menus. \citet{chambers2026belief} study a population of Bayesian agents with heterogeneous beliefs, which is equivalent to a finite mixture of Luce rules. On each menu, their analyst observes the distribution of choice probabilities in the population, but cannot match the agents across menus. For populations with a fixed number of agents, they characterize the collections of menus for which the mixture is generically identified. In contrast, the analyst in this paper observes only the average of the choice probabilities of the types.

The rest of the paper proceeds as follows. Section~\ref{sec:setup} describes the model and the observed data. Section~\ref{sec:identification} presents the main identification result. Sections~\ref{sec:separation} and~\ref{sec:recovery} provide its proof as well as the procedure that recovers the utilities and the weights from the data. Section~\ref{sec:discussion} presents the additional results. Section~\ref{sec:conclusion} concludes.

\section{Setup}\label{sec:setup}

Let \(X\) be a finite set of \(N\) alternatives. A \emph{menu} is a nonempty subset of \(X\). Let \(\DD\) be a nonempty collection of menus, called the \emph{domain}, on which choices are observed. The domain can be a strict subset of the collection of all menus. A \emph{stochastic choice function} on \(\DD\) is a mapping \(\rho:X\times\DD\to[0,1]\) such that \(\rho(a,S)>0\) only if \(a\in S\) and \(\sum_{a\in S}\rho(a,S)=1\) for all \(S\in\DD\). The number \(\rho(a,S)\) is the probability that \(a\) is chosen from the menu \(S\).

A \emph{utility function} is a map \(u:X\to\RR_{++}\). For a menu \(S\), write \(u(S)=\sum_{a\in S}u(a)\). An agent with utility function \(u\) who follows the Luce rule \citep{luce1959individual} chooses \(a\) from \(S\) with probability \(u(a)/u(S)\). The population consists of \(K\) types. Type \(k\) has utility function \(u_k\) and makes up a share \(\alpha_k\) of the population, and every type follows the Luce rule. The analyst observes only the choice probabilities of the population as a whole.

\begin{definition}
A stochastic choice function \(\rho\) on \(\DD\) is a \emph{finite Luce mixture} if there exist a positive integer \(K\), utility functions \(u_1,\ldots,u_K:X\to\RR_{++}\), and weights \(\alpha_1,\ldots,\alpha_K>0\) with \(\sum_k\alpha_k=1\) such that, for all \(S\in\DD\) and \(a\in S\),
\begin{equation}\label{eq:model}
 \rho(a,S)=\sum_{k=1}^K\alpha_k\frac{u_k(a)}{u_k(S)} .
\end{equation}
The tuple \((u_k,\alpha_k)_{k=1}^K\) is a \emph{representation} of \(\rho\) as a Luce mixture with \(K\) types.
\end{definition}

As is standard in the Luce model, uniqueness of the representation is only possible up to scale normalization. This is because multiplying a utility function \(u_k\) by a positive constant does not change any ratio \(u_k(a)/u_k(S)\). In addition, one can always relabel the types without changing the observed choice probabilities. Accordingly, I call two representations with \(K\) types \emph{equivalent} if one is obtained from the other by rescaling the utility functions and relabeling the types. A finite Luce mixture \(\rho\) that has a representation with \(K\) types is \emph{identified} on \(\DD\) if all of its representations with \(K\) types are equivalent. The number \(K\) is fixed throughout and assumed to be known by the analyst. In Section~\ref{sec:number}, I discuss when \(K\) can be inferred from observed choice data.

Whether a Luce mixture is identified depends on the domain \(\DD\). With every menu added to the domain, a representation has to satisfy further equations of the form \eqref{eq:model}, so a mixture that is identified on \(\DD\) is identified on every larger domain, in particular on the collection of all menus. In what follows, I consider small domains on which identification is possible.

The domains used in this paper are constructed from two disjoint sets of alternatives, a \emph{base} \(B\) and a \emph{pool} \(P\), given by
\[
 B=\{b_1,\ldots,b_K\},\qquad P=\{p_1,\ldots,p_q\}.
\]
The base is assumed to have as many alternatives as there are types. Every menu in the domain is an \emph{augmentation} of the base, i.e., the base together with a possibly empty set of other alternatives. I assume that the domain includes the base \(B\) itself, which is the empty augmentation, and every singleton augmentation \(B\cup\{t\}\) for \(t\in X\setminus B\). In addition, it includes some nonsingleton augmentations, in which two or more pool alternatives are added to the base. Formally, let \([q]=\{1,\ldots,q\}\) and \(P_J=\{p_j:j\in J\}\) for \(J\subseteq[q]\), and let \(\FF\subseteq2^{[q]}\) be a family of subsets of \([q]\) that contains \(\varnothing\) and all singletons. The domain is
\[
 \DD=\{B\cup P_J:J\in\FF\}\ \cup\ \{B\cup\{t\}:t\in X\setminus(B\cup P)\}.
\]

Let \(m=|\FF|\) be the number of members of \(\FF\). By the assumption on the domain, it satisfies \(q+1\leq m\leq 2^q\). Let \(e=m-q-1\) be the number of members of \(\FF\) with two or more elements, which I call its nonsingleton members. They correspond to nonsingleton augmentations of \(B\) in the domain. Thus, the domain has \(N-K-q+m = N-K+e+1\) menus. On every menu in the domain, only the choice probabilities of the base alternatives are assumed to be observable. The observed dataset is therefore \(\{\rho(b,S)\}_{b\in B, S\in \DD}\). Accordingly, from here on, a Luce mixture with \(K\) types is called identified if every representation with \(K\) types that generates the same observed dataset is equivalent to it.

For example, let \(K=2\), \(B=\{b_1,b_2\}\), \(P=\{p_1,p_2,p_3\}\), and \(X=B\cup P\). Let \(\FF\) consist of \(\varnothing\), the three singletons, and the pairs \(\{1,2\}\) and \(\{1,3\}\). Then, \(m=6\) and \(e=2\), and the observed menus are
\[
 B,\quad B\cup\{p_1\},\quad B\cup\{p_2\},\quad B\cup\{p_3\},\quad B\cup\{p_1,p_2\},\quad B\cup\{p_1,p_3\}.
\]
The observed data are the choice probabilities of \(b_1\) and \(b_2\) on these six menus.

Let \(M\) be the \(K\times m\) matrix that collects the choice probabilities of the base alternatives on the menus \(B\cup P_J\), with one row for each base alternative and one column for each \(J\in\FF\). Let \(W\) be the \(K\times K\) matrix of base utilities, with one row for each base alternative and one column for each type, and let \(\diag(\alpha_1,\ldots,\alpha_K)\) be the diagonal matrix of the weights. Lastly, let \(D\) be the \(K\times m\) matrix that collects, for each type and each \(J\in\FF\), the reciprocal of the utility of the menu \(B\cup P_J\). That is, for all \(i,k\in\{1,\ldots,K\}\) and \(J\in\FF\),
\[
 M_{iJ}=\rho(b_i,B\cup P_J),\qquad
 W_{ik}=u_k(b_i),\qquad
 D_{kJ}=\frac1{u_k(B\cup P_J)} .
\]
For the base alternatives on these menus, the model in equation \eqref{eq:model} can then be written as
\begin{equation}\label{eq:factor}
 M=W\diag(\alpha_1,\ldots,\alpha_K)D.
\end{equation}
The matrix \(M\) is the observed data on the menus \(B\cup P_J\), and the three matrices on the right-hand side contain the unknown weights and utilities. Write \(w_k\) for the \(k\)th column of \(W\) and \(d_k\) for the \(k\)th row of \(D\), which belong to type \(k\). The base choice probabilities on the menus \(B\cup\{t\}\), where \(t\in X\setminus(B\cup P)\), are not part of \(M\). They are used only in Section~\ref{sec:recovery}, to recover the utilities of the alternatives outside \(B\cup P\).

\section{Generic Identification}\label{sec:identification}

In this section, I provide the main identification result for the model. To state the result, I first formalize the notion of \emph{genericity}. A utility profile lists the utility values for all types and alternatives. Let \(\mathcal U_{+}=\RR_{++}^{K\times N}\) be the space of positive utility profiles, which are the profiles allowed in the model. To use the toolkit from algebraic geometry, I extend this space to allow for arbitrary complex numbers. Let \(\mathcal U=\CC^{K\times N}\) be the extended space of utility profiles. Profiles outside \(\mathcal U_{+}\) are only used to prove the results in the paper. An \emph{algebraic subset} of \(\mathcal U\) is the set of common zeros of finitely many polynomials in the \(KN\) utilities, and it is \emph{proper} if it is not all of \(\mathcal U\). A property holds for \emph{generic} utilities if there is a proper algebraic subset of \(\mathcal U\), called an \emph{exceptional set}, such that the property holds for every profile in \(\mathcal U_{+}\) outside it. A profile in the exceptional set is called \emph{exceptional}. Since no proper algebraic subset of \(\mathcal U\) contains \(\mathcal U_{+}\), a property that holds for generic utilities holds on an open subset of \(\mathcal U_{+}\) of full measure. In the language of algebraic geometry, the algebraic subsets are the closed sets of the Zariski topology on \(\mathcal U\), and \(\mathcal U_{+}\) is dense in this topology.

The exceptional set of the main result does not change when the utility function of a type is multiplied by a positive constant. Hence, a utility profile is exceptional if and only if its normalization with \(u_k(B)=1\) for all types is, and genericity is unaffected by the scale normalization. The following main result provides a condition on the domain \(\DD\) under which the model is identified for generic utilities and every strictly positive weight vector.

\begin{theorem}[Generic Identification]\label{thm:identification}
Let \(K\ge2\) and \(N\ge K+q\), and let \(\FF\) be a family as in Section~\ref{sec:setup} with \(e\ge K\). For generic utilities and every strictly positive weight vector, the Luce mixture with \(K\) types that they generate on \(\DD\) is identified from the data \(\{\rho(b,S)\}_{b\in B,\,S\in\DD}\). That is, let \((u_k,\alpha_k)_{k=1}^K\) and \((u'_k,\alpha'_k)_{k=1}^K\) be two representations with \(K\) types such that the utility profile of at least one of them is not exceptional. If the two representations generate the same data, then they are equivalent, i.e., one is obtained from the other by rescaling the utility functions and relabeling the types.
\end{theorem}

A few things about the theorem are worth noting. First, the family \(\FF\), as defined in Section~\ref{sec:setup}, is only required to have at least \(K\) nonsingleton members. For example, it need not be closed under taking subsets. Second, the proof of the theorem shows that the exceptional set restricts only the utilities of the base and pool alternatives. The utilities of the alternatives outside \(B\cup P\) are unrestricted. Third, the result holds for every strictly positive weight vector, and, in particular, equal weights are not excluded. Hence, Theorem~\ref{thm:identification} is stronger than a result that holds generically in the utilities and the weights jointly. This weaker notion of genericity is used in Section~\ref{sec:discussion}, for example when the number of types is not known. The reason for this stronger result is that the weights enter equation~\eqref{eq:factor} only through an invertible diagonal matrix. Lastly, the proof is given in Sections~\ref{sec:separation} and~\ref{sec:recovery}. It is constructive, and the procedure that recovers the representation from the data is described in Section~\ref{sec:recovery}.

The intuition for the condition \(e\ge K\) is as follows. By equation~\eqref{eq:factor}, every row of \(M\) is a linear combination of the rows of \(D\), and for generic utilities the converse also holds. Hence, each row \(d_k\) of \(D\) is a linear combination of the observed rows of \(M\). Such a combination has \(K\) coefficients. Under the normalization \(u_k(B)=1\), the entry of \(d_k\) for \(\varnothing\) (corresponding to the menu \(B\)) equals one, which leaves \(K-1\) unknown coefficients. Since the entries of \(d_k\) are reciprocals of the menu utilities \(u_k(B\cup P_J)\) and menu utilities are additive in the alternatives, the entry for a nonsingleton member \(J\) is determined by the entries for \(\varnothing\) and the singletons. In this way, each nonsingleton member of \(\FF\) gives one equation in the \(K-1\) unknown coefficients. There are strictly more equations than unknowns exactly when \(e\ge K\). If \(e=K-1\), there are \(K-1\) polynomial equations in \(K-1\) unknowns, and such a system can have finitely many solutions that include spurious ones in addition to the \(K\) true ones. One additional equation rules out the spurious solutions. Section~\ref{sec:separation} makes this argument rigorous, and Section~\ref{sec:sharp} shows that the condition cannot be weakened in general.

The next corollary addresses the case in which all nonsingleton members of \(\FF\) are pairs. This design keeps the observed menus as small as possible.

\begin{corollary}[Pair Design]\label{cor:pairdesign}
Let \(q_K\) be the smallest number of pool alternatives for which the number of available pairs is at least \(K\). That is,
\[
 q_K=\min\{q\ge2:\tbinom q2\ge K\}
     =\left\lceil\frac{1+\sqrt{1+8K}}2\right\rceil .
\]
Suppose \(N\ge K+q_K\), and let the pool have \(q_K\) alternatives. If \(\FF\) consists of the empty set, all singletons, and any \(K\) distinct pairs, then the model is identified on \(\DD\) for generic utilities and every strictly positive weight vector.
\end{corollary}

The result follows from Theorem~\ref{thm:identification}, since this family has \(e=K\) nonsingleton members, which is made feasible given the definition of \(q_K\). There are finitely many ways to choose the \(K\) pairs, and a finite union of proper algebraic subsets is a proper algebraic subset. Hence, a single exceptional set works for every choice of the pairs. Note that in this design, the maximal menu size is \(K+2\) and \(N+1\) menus are used for identification (the menu \(B\), which is the empty augmentation, \(N-K\) singleton augmentations, and \(K\) pair augmentations).

To illustrate, if \(K=2\), the corollary applies when \(N\geq 5\). There are stronger results in the literature for this case, which establish identification with \(N\geq 4\) by using different domains \citep{zhao2019structured,zhang2022identifiability,suleymanov2026alignment}. For \(K=3\), the corollary applies when \(N\geq 6\).

The theorem in this section assumes \(K\geq 2\). For \(K=1\), a standard argument uniquely identifies all the utilities up to scale normalization. By fixing the utility of a reference alternative \(a\in X\) as one, one can identify the utilities of all other alternatives by evaluating the ratio \(\rho(b,\{a,b\})/\rho(a,\{a,b\})\).

\section{Separation of True from Spurious Types}\label{sec:separation}

The proof of Theorem~\ref{thm:identification} has two main steps. The first step is to show that the observed data rule out any spurious types. This step is carried out in this section. Ruling out the spurious types does not by itself give the utilities and weights of the true types. The second step, which is carried out in the next section, is constructive. It shows how the observed data can be used to recover the utilities and weights, and it completes the proof of uniqueness.

Consider the factorization in equation~\eqref{eq:factor}, \(M=W\diag(\alpha_1,\ldots,\alpha_K)D\). Here, \(M\) is the matrix of observed base choice probabilities, and the matrices \(W\) and \(D\) are built from the unobserved utilities. Suppose \(W\) is invertible. Since every weight \(\alpha_k\) is strictly positive, the matrix multiplying \(D\) in equation~\eqref{eq:factor} is then invertible, so the rows of \(M\) and the rows of \(D\) span the same subspace. This subspace is therefore known from the data, although the individual rows \(d_k\) of \(D\) are not.

Suppose, in addition to \(W\) being invertible, that the rows of \(D\) are linearly independent. Both conditions hold for generic utilities, as shown after Lemma~\ref{lem:independence}. As in the definition of genericity in Section~\ref{sec:identification}, the arguments below allow complex numbers. For any \(c\in\CC^K\), equation~\eqref{eq:factor} gives
\[
 c^\top M=\sum_{s=1}^K\alpha_s\,(c^\top w_s)\,d_s, \quad \text{where} \quad c^\top w_s=\sum_{i=1}^K c_i\,u_s(b_i).
\]
By independence, this combination of the observed rows of \(M\) is a nonzero multiple of \(d_k\) exactly when \(c\) is orthogonal to the base utilities of every type \(s\ne k\) and not to those of type \(k\). That is,
\[
 c^\top w_s=0\quad\text{for every }s\ne k, \quad \text{and} \quad c^\top w_k\ne0 .
\]
Since \(W\) is invertible, such a \(c\) exists and is unique up to scale. Call the vector of reciprocal menu utilities of a type its \emph{reciprocal vector}. For type \(k\), this is the row \(d_k\) of \(D\). Hence, the subspace spanned by the rows of \(M\) contains the reciprocal vectors of the \(K\) true types. Since \(W\) is unknown, they cannot be found by solving for \(c\). The remaining task in this section is to show that, for generic utilities, this subspace contains the reciprocal vector of no spurious type, that is, of no type whose reciprocal vector points in a direction other than these \(K\).

A key observation is that the \(K\) rows of \(D\) are, up to scale, values of one function. Let \(x_{kj}\) denote the type-\(k\) utility of a pool alternative \(p_j\) relative to the utility of the base, and collect them in the vector \(x_k\) with \(q\) entries:
\[
 x_{kj}=\frac{u_k(p_j)}{u_k(B)}\quad\text{for every }j=1,\ldots,q .
\]
Call \(x_k\) the \emph{relative pool utilities} of type \(k\). The utility of a menu \(B\cup P_J\) can then be written as
\[
 u_k(B\cup P_J)=u_k(B)+\sum_{j\in J}u_k(p_j)=u_k(B)\Bigl(1+\sum_{j\in J}x_{kj}\Bigr).
\]
Taking reciprocals gives
\[
 D_{kJ}=\frac1{u_k(B\cup P_J)}=\frac1{u_k(B)}\cdot\frac1{1+\sum_{j\in J}x_{kj}} .
\]
The first factor depends only on the utility of the base and not on \(J\). The second depends on the type only through \(x_k\). This motivates the following notation. For every vector \(x\in\CC^q\) and every \(J\in\FF\), define
\[
 \ell_J(x)=1+\sum_{j\in J}x_j ,
\]
so that \(u_k(B\cup P_J)=u_k(B)\,\ell_J(x_k)\). For every \(x\) at which no \(\ell_J(x)\) is zero, let \(f(x)\) be the vector with entries
\[
 f(x)_J=\frac1{\ell_J(x)}\quad\text{for every }J\in\FF .
\]
Thus, \(f(x)\) has \(m=|\FF|\) entries, one for each menu \(B\cup P_J\), and
\[
 d_k=\frac1{u_k(B)}\,f(x_k)^\top .
\]
Each row of \(D\) is a nonzero multiple of a value of the same function \(f\), taken at that type's relative pool utilities. Note that the entry of \(f(x)\) for \(J=\varnothing\) equals one, and the entry for a singleton \(J=\{j\}\) equals \(1/(1+x_j)\), so the singleton entries determine \(x\). Recovering the direction of \(d_k\) therefore recovers the relative pool utilities of type \(k\).

Let \(\Omega\) denote the set on which \(f\) is defined,
\[
 \Omega=\{x\in\CC^q:\ell_J(x)\ne0\text{ for every }J\in\FF\},
\]
which contains every \(x\) with positive entries. Let \(f'(x)\) denote the Jacobian of \(f\) at \(x\), that is, the \(m\times q\) matrix of its partial derivatives. Its rows are indexed by the members \(J\) of \(\FF\) and its columns by the pool indices \(j=1,\ldots,q\), and the entry in row \(J\) and column \(j\) is \(\partial f(x)_J/\partial x_j\). Note that the entry is zero when \(j\notin J\).

The identification problem can now be stated geometrically. By the previous paragraphs, the data reveal the subspace spanned by \(f(x_1),\ldots,f(x_K)\). No spurious type remains if these are the only values of \(f\) in that subspace. In other words, \(f(y)\) must not belong to this subspace for any \(y\in\Omega\) other than \(x_1,\ldots,x_K\). A count of dimensions suggests when no such \(y\) exists. A \(K\)-dimensional subspace of \(\CC^m\) is cut out by \(m-K\) linear equations, and \(y\) has \(q\) free coordinates. There are strictly more equations than unknowns when \(m-K>q\), which holds exactly when \(e\ge K\). This is the condition in Theorem~\ref{thm:identification}, and the count matches the intuition provided in Section~\ref{sec:identification}, seen from the other side. There, the unknowns were the \(K-1\) coefficients of a vector in the subspace, and the \(e\) equations required it to be a value of \(f\). In both counts, there are \(e-K+1\) more equations than unknowns. The rest of this section makes this argument rigorous. First, the values of \(f\) are shown to be as independent as possible. Then, it is shown that, for generic points \(x_1,\ldots,x_K\), no other value of \(f\) is a linear combination of \(f(x_1),\ldots,f(x_K)\).

\subsection{Rank and Utility Variation}\label{sec:rankvar}

The first lemma collects three facts about the function \(f\). In the geometric picture, the values of \(f\) trace out a surface in \(\CC^m\). Part (a) says that this surface is not contained in any proper subspace. Part (b) says that the surface is \(q\)-dimensional at every point, and that moving \(x\) never moves \(f(x)\) along itself. Part (c) is the consequence of part (a) used most often in the remaining steps. It says that the values of \(f\) at \(r\le m\) generic points of \(\Omega\) are linearly independent. Here, we say that a property holds for \emph{generic points} \(x_1,\ldots,x_r\) of \(\Omega\) if there is a nonzero polynomial in their coordinates such that the property holds at every choice of the points outside the zero set of this polynomial.

\begin{lemma}[Generic Independence]\label{lem:independence}
\leavevmode
\begin{enumerate}[label=(\alph*),nosep]
\item The vectors \(f(x)\), taken over all \(x\in\Omega\), span \(\CC^m\). Equivalently, if coefficients \(\lambda_J\) satisfy \(\sum_{J\in\FF}\lambda_J f(x)_J=0\) for every \(x\in\Omega\), then every \(\lambda_J\) is zero.
\item For every \(x\in\Omega\), the \(m\times(q+1)\) matrix whose columns are \(f(x)\) and the \(q\) columns of \(f'(x)\) has rank \(q+1\).
\item Let \(r\le m\). There is a nonzero polynomial \(G\) in \(rq\) variables such that, for all points \(x_1,\ldots,x_r\in\Omega\) with \(G(x_1,\ldots,x_r)\ne0\), the vectors \(f(x_1),\ldots,f(x_r)\) are linearly independent. In particular, the collection \(\{f(x_1),\ldots,f(x_r)\}\) is linearly independent for generic points of \(\Omega\).
\end{enumerate}
\end{lemma}

\begin{proof}
(a) The vectors \(f(x)\) fail to span \(\CC^m\) exactly when there are coefficients \(\lambda_J\), not all zero, such that \(\sum_{J\in\FF}\lambda_J f(x)_J=0\) for every \(x\in\Omega\). So, the two formulations in the statement of the lemma are equivalent. Recall that \(f(x)_J=1/\ell_J(x)\), where \(\ell_J(x)=1+\sum_{j\in J}x_j\). Suppose
\[
 \sum_{J\in\FF}\frac{\lambda_J}{\ell_J(x)}=0\quad\text{for every }x\in\Omega .
\]
Multiplying by the product of all the denominators gives
\[
 P(x)=\sum_{J\in\FF}\lambda_J\prod_{J'\in\FF,\ J'\ne J}\ell_{J'}(x)=0\quad\text{for every }x\in\Omega .
\]
The function \(P(\cdot)\) is a polynomial, and \(\Omega\) is the complement of finitely many hyperplanes, hence dense in \(\CC^q\). By continuity, \(P(\cdot)\) vanishes on all of \(\CC^q\).

Fix a nonempty \(J_0\in\FF\). The claim is that there is a point \(x^\ast\) with \(\ell_{J_0}(x^\ast)=0\) and \(\ell_J(x^\ast)\ne0\) for every other \(J\in\FF\). Since \(\ell_\varnothing(\cdot)=1\), only the nonempty \(J\ne J_0\) need to be considered. For such a \(J\), the functions \(\ell_J\) and \(\ell_{J_0}\) both have constant term one and involve different sets of variables, so neither is a multiple of the other. The hyperplanes \(\{\ell_J=0\}\) and \(\{\ell_{J_0}=0\}\) are therefore distinct, and the first meets the second in a lower-dimensional set. Finitely many lower-dimensional sets do not cover the hyperplane \(\{\ell_{J_0}=0\}\), which proves the claim.

Lastly, evaluate \(P(\cdot)\) at \(x^\ast\). Every term with \(J\ne J_0\) contains the factor \(\ell_{J_0}(x^\ast)=0\). The term with \(J=J_0\) equals \(\lambda_{J_0}\) times a product of nonzero numbers. Hence, \(P(x^\ast)=0\) implies \(\lambda_{J_0}=0\). This holds for every nonempty \(J_0\in\FF\). The equation \(\sum_{J\in\FF}\lambda_J f(x)_J=0\) then reduces to \(\lambda_\varnothing/\ell_\varnothing(x)=\lambda_\varnothing=0\), completing the proof of part (a).

(b) Note that the entries of \(f'(x)\) are given by
\[
 \frac{\partial f(x)_J}{\partial x_j}=
 \begin{cases}
 -1/\ell_J(x)^2 & \text{if } j\in J,\\
 0 & \text{if } j\notin J .
 \end{cases}
\]
Consider the \(m\times(q+1)\) matrix whose columns are \(f(x)\) and the \(q\) columns of \(f'(x)\), and take its \(q+1\) rows indexed by \(\varnothing\) and the singletons \(\{1\},\ldots,\{q\}\), which belong to \(\FF\) by construction. In the row for \(\varnothing\), the entry of \(f(x)\) is one and the entries of \(f'(x)\) are zero. In the row for \(\{j\}\), the only nonzero entry of \(f'(x)\) is \(-1/(1+x_j)^2\), which is in column \(j\). These \(q+1\) rows then form a lower triangular \((q+1)\times(q+1)\) submatrix whose diagonal entries are \(1\) and \(-1/(1+x_j)^2\) for \(j=1,\ldots,q\). All of them are nonzero, so the submatrix is invertible. Hence, the original matrix has rank \(q+1\).

(c) The first step is to find one choice of points \(x_1,\ldots,x_r\in\Omega\) for which the vectors \(f(x_1),\ldots,f(x_r)\) are independent, where \(r\le m\). This is done inductively using part (a). Suppose \(x_1,\ldots,x_s\in\Omega\) have been chosen with \(f(x_1),\ldots,f(x_s)\) independent, and \(s<r\). Their span has dimension \(s<m\), so it is a proper subspace of \(\CC^m\). By part (a), for some \(x_{s+1}\in\Omega\), \(f(x_{s+1})\) is outside the span of the first \(s\) vectors. After \(r\) steps, the \(m\times r\) matrix with columns \(f(x_1),\ldots,f(x_r)\) has rank \(r\), so one of its \(r\times r\) minors is nonzero at this choice.

Now, regard this minor as a function of the points \(x_1,\ldots,x_r\in\Omega\). Its entries are the reciprocals \(1/\ell_J(x_k)\). Multiplying the minor by all the denominators \(\ell_J(x_k)\) results in a polynomial \(G\) in the coordinates of \(x_1,\ldots,x_r\). On \(\Omega\) the denominators are nonzero, so \(G\) vanishes exactly where the minor does. In particular, \(G\) is nonzero at the choice of points in the preceding paragraph, so it is not the zero polynomial. Moreover, wherever \(G(x_1,\ldots,x_r)\ne0\), the minor is nonzero, and hence the vectors \(f(x_1),\ldots,f(x_r)\) are independent. Thus, \(G\) is the required polynomial, and the last claim of part (c) follows from the definition of generic points.
\end{proof}

The argument in the beginning of this section relied on \(W\) being invertible and the rows of \(D\) being independent for generic utilities. Using Lemma~\ref{lem:independence}, this can be formalized as follows.

\begin{itemize}[nosep]
\item \emph{The rows of \(D\) are linearly independent.} Each row \(d_k\) is a nonzero multiple of \(f(x_k)\). Since \(e\ge K\) implies \(K\le m\), part (c) of the lemma with \(r=K\) applies. The rows are independent whenever \(G(x_1,\ldots,x_K)\ne0\). Substituting \(x_{kj}=u_k(p_j)/u_k(B)\) and clearing the nonzero denominators \(u_k(B)\) turns this into a polynomial condition on the utilities.
\item \emph{The matrix \(W\) is invertible.} The determinant of \(W\) is a polynomial in the base utilities. It is not the zero polynomial, as the matrix corresponding to utilities \(u_k(b_k)=2\) and \(u_k(b_i)=1\) for \(i\ne k\) has determinant \(K+1\).
\end{itemize}

Lastly, note that by multiplying the polynomials in the two parts above, a single exceptional set can be constructed so that both conditions hold outside it. To see that the product is not the zero polynomial, fix positive base utilities with \(\det W\ne0\). A nonzero polynomial cannot vanish at every point with positive entries, so there are points \(x_1,\ldots,x_K\) with positive entries at which \(G\ne0\). Setting \(u_k(p_j)=x_{kj}\,u_k(B)\) gives a positive profile at which \(\det W\ne0\) and \(G\ne0\) simultaneously. Both conditions therefore hold outside a single proper algebraic subset of utility profiles.

This completes the first half of the argument in the proof of Theorem~\ref{thm:identification}. For generic utilities, the data reveal the subspace spanned by \(f(x_1),\ldots,f(x_K)\), and these \(K\) vectors are independent. The next subsection shows that the subspace contains no other value of \(f\).

\subsection{The Separation Result}

The intuition for ruling out spurious types is as follows. Let \(r\ge2\), and consider generic points \(x_1,\ldots, x_r\in \Omega\). Let \(L=\Span\{f(x_1),\ldots,f(x_r)\}\), and write \(\operatorname{im}f'(x)\) for the column space of \(f'(x)\). Suppose that some other value of \(f\) belongs to \(L\). Then, for some \(y\) distinct from \(x_1,\ldots, x_r\),
\[
 f(y)=\sum_{k=1}^r \gamma_k f(x_k).
\]
Suppose that every \(\gamma_k\) is nonzero. This is without loss of generality, as the points with zero coefficients can be dropped. Now, assume that the above equation continues to hold for small changes in the points. As the points change, \(y\) and the coefficients would need to change to satisfy the equality. Change the \(j\)th coordinate of \(x_1\). The right-hand side changes by \(\gamma_1\,\partial_jf(x_1)\), plus terms that come from the changing coefficients, which lie in \(L\). The left-hand side changes by \(f'(y)\) applied to the change in \(y\), which is a vector in \(\operatorname{im}f'(y)\). So, up to vectors in \(L\), every column of \(f'(x_1)\) lies in \(\operatorname{im}f'(y)\), and likewise every column of \(f'(x_2)\). This is a contradiction, as \(\operatorname{im}f'(y)\) has dimension only \(q\) and the next lemma shows that the columns of \(f'(x_1)\) and \(f'(x_2)\) together add at least \(q+1\) dimensions to \(L\). Proposition~\ref{prop:separation} then makes this argument precise and justifies the assumption behind it.

\begin{lemma}[A Rank Bound]\label{lem:rankbound}
Let \(2\le r\le e\). For generic points \(x_1,\ldots,x_r\in\Omega\), the space \(L=\Span\{f(x_1),\ldots,f(x_r)\}\) has dimension \(r\), and
\begin{equation}\label{eq:rankbound}
 \dim\bigl(L+\operatorname{im}f'(x_1)+\operatorname{im}f'(x_2)\bigr)
 \ \ge\ r+q+1 .
\end{equation}
\end{lemma}
\begin{proof}
The left-hand side of the bound~\eqref{eq:rankbound} is the rank of the matrix whose columns are \(f(x_1),\ldots,f(x_r)\) and the columns of \(f'(x_1)\) and \(f'(x_2)\). To prove the result, it suffices to find one choice of points in \(\Omega\) at which this rank is at least \(r+q+1\). Some minor of that size is then nonzero at that choice, and, as in the proof of Lemma~\ref{lem:independence}(c), clearing its denominators gives a nonzero polynomial in the coordinates of the points. The rank is then at least \(r+q+1\) outside the zero set of this polynomial. By Lemma~\ref{lem:independence}(c), \(\dim L=r\) outside the zero set of a second nonzero polynomial. Both statements hold where the product of the two polynomials is nonzero. The points are constructed in three steps. The first step chooses all points except \(x_2\), and the second and third steps choose \(x_2\) and show that this choice of points satisfies the rank bound.

\emph{Step 1.} Fix \(x_1\in\Omega\). By Lemma~\ref{lem:independence}(b), \(f(x_1)\) and the columns of \(f'(x_1)\) span a subspace of dimension \(q+1\). This leaves \(m-q-1=e\ge r\) dimensions. By Lemma~\ref{lem:independence}(a), points \(x_3,\ldots,x_r\) can be added one at a time, each chosen so that its value of \(f\) lies outside the span obtained so far. If \(r=2\), no point is added. The resulting subspace is
\[
 U=\Span\{f(x_1),\operatorname{im}f'(x_1),f(x_3),\ldots,f(x_r)\},
\]
with \(\dim U=(q+1)+(r-2)=q+r-1\). The subspace \(U\) falls short of \(\CC^m\) by \(m-(q+r-1)=e-r+2\) dimensions, which is at least two because \(r\le e\). Hence, there are two linearly independent vectors \(a,b\in\CC^m\) with \(a^\top u=b^\top u=0\) for every \(u\in U\).

\emph{Step 2.} By Lemma~\ref{lem:independence}(a), the function \(b^\top f(x)\) is not identically zero on \(\Omega\). As in the proof of the previous lemma, multiplying \(b^\top f(x)\) by the denominators \(\ell_J(x)\) gives a nonzero polynomial that vanishes exactly where \(b^\top f(x)\) does. Hence, \(b^\top f(x)\ne0\) on a dense open subset of \(\Omega\), and the ratio \(a^\top f(x)/b^\top f(x)\) is defined on this subset. This ratio is not constant. If it were equal to a constant \(\kappa\), then \((a-\kappa b)^\top f(x)=0\) on this dense open subset of \(\Omega\), and hence, by continuity, for every \(x\in \Omega\). The vector \(a-\kappa b\) is nonzero because \(a\) and \(b\) are independent, which contradicts Lemma~\ref{lem:independence}(a). The set on which the ratio is defined is the complement in \(\CC^q\) of the zero set of a nonzero polynomial. Such a set is connected, and a differentiable function on a connected open set whose partial derivatives all vanish is constant. Since the ratio is not constant, for some coordinate \(j\) and some point \(x_2\in\Omega\) with \(b^\top f(x_2)\ne0\), the \(j\)th partial derivative of the ratio is nonzero at \(x_2\). By the quotient rule, this implies
\[
 \bigl(b^\top f(x_2)\bigr)\bigl(a^\top\partial_j f(x_2)\bigr)-\bigl(a^\top f(x_2)\bigr)\bigl(b^\top\partial_j f(x_2)\bigr)\ne0 .
\]

\emph{Step 3.} Suppose \(\lambda f(x_2)+\mu\,\partial_jf(x_2)\in U\) for some coefficients \(\lambda,\mu\). Since \(a^\top u=b^\top u=0\) on \(U\), this implies a system of two linear equations in \(\lambda\) and \(\mu\) given by
\[
 \lambda\,a^\top f(x_2)+\mu\,a^\top\partial_jf(x_2)=0, \quad \text{and} \quad
 \lambda\,b^\top f(x_2)+\mu\,b^\top\partial_jf(x_2)=0 .
\]
The determinant of the matrix corresponding to this system is, up to a sign change, the nonzero expression in Step~2. This implies \(\lambda=\mu=0\). In particular, neither \(f(x_2)\) nor \(\partial_jf(x_2)\) belongs to \(U\), and they are independent. Thus, \(f(x_2)\) and \(\partial_jf(x_2)\) add two dimensions to \(U\), and together with \(U\), they span a space of dimension \((q+r-1)+2=r+q+1\). This space is contained in \(L+\operatorname{im}f'(x_1)+\operatorname{im}f'(x_2)\), so the bound~\eqref{eq:rankbound} holds at this choice of points.
\end{proof}

\begin{proposition}[Generic Separation]\label{prop:separation}
Let \(e\ge K\). For generic \(x_1,\ldots,x_K\in\Omega\),
\begin{equation}
 \Span\{f(x_1),\ldots,f(x_K)\}\ \cap\ f(\Omega)
       =\{f(x_1),\ldots,f(x_K)\}.
\end{equation}
That is, if \(y\in\Omega\) and \(f(y)\) is a linear combination of \(f(x_1),\ldots,f(x_K)\), then \(y\) is one of \(x_1,\ldots,x_K\).
\end{proposition}
\begin{proof}
Suppose \(y\in\Omega\) and \(f(y)=\sum_{k=1}^K\gamma_k f(x_k)\), and let \(R\) be the set of indices \(k\) with \(\gamma_k\ne0\). If \(R\) is empty, then \(f(y)=0\), which is impossible because the entry of \(f(y)\) for \(\varnothing\) is one. If \(R=\{k\}\), comparing the entries for \(\varnothing\) gives \(\gamma_k=1\), so \(f(y)=f(x_k)\), and the singleton entries then give \(y=x_k\). It remains to show that, for generic points, this equation cannot hold with two or more nonzero coefficients. There are finitely many possible sets \(R\), and a finite product of nonzero polynomials is a nonzero polynomial, so it suffices to consider one of them. After relabeling, let \(R=\{1,\ldots,r\}\) with \(2\le r\le K\). It needs to be shown that there is a nonzero polynomial \(\Delta\) in the coordinates of \(x_1,\ldots,x_r\) with the property that if \(x_1,\ldots,x_r\in\Omega\) and \(\Delta(x_1,\ldots,x_r)\ne0\), then no \(y\in\Omega\) and no nonzero numbers \(\gamma_1,\ldots,\gamma_r\) satisfy
\begin{equation}\label{eq:relation}
 f(y)=\sum_{k=1}^r \gamma_k f(x_k).
\end{equation}
The argument behind this result was sketched before Lemma~\ref{lem:rankbound}, and it is formalized in the two steps below. The main obstacle in the argument is that a solution \((y,\gamma)\) to equation~\eqref{eq:relation}, even if one exists at every configuration of points, is not known to vary differentiably with the points. This is addressed in the first step by treating the coordinates of the points as symbols. A solution is then an algebraic expression in these symbols, and differentiation that follows the usual rules is a well-defined algebraic operation for such expressions. The argument then shows that no such solution \((y,\gamma)\) exists. The second step uses this to find the polynomial \(\Delta\).

\emph{Step 1.} Treat the \(rq\) coordinates \(x_{kj}\) of the points \(x_1,\ldots,x_r\) as symbols rather than numbers. Let \(F\) be the field of rational functions in these symbols with complex coefficients, and let \(\overline F\) be its algebraic closure. An element of \(\overline F\) is a root of a polynomial with coefficients in \(F\), and may be thought of as an algebraic function of the coordinates. The entries of \(f(x_k)\) and \(f'(x_k)\) are ratios of polynomials in the symbols, and hence belong to \(F\). I next show that equation~\eqref{eq:relation} has no solution in which the entries of \(y\) and the coefficients \(\gamma_k\) belong to \(\overline F\), and every \(\gamma_k\) and every \(\ell_J(y)\) is nonzero.

The first fact is that partial differentiation with respect to a symbol \(x_{kj}\), written \(\partial_{kj}\), extends from \(F\) to \(\overline F\) by implicit differentiation. Suppose \(z\in\overline F\) has minimal polynomial \(P(\cdot)\) over \(F\), i.e., \(P(\cdot)\) is the polynomial of least degree with coefficients in \(F\) that has \(z\) as a root. Differentiating \(P(z)=0\) gives \(\partial_{kj}z=-(\partial_{kj}P)(z)/P'(z)\), where \(\partial_{kj}P\) is \(P(\cdot)\) with its coefficients differentiated. The denominator is nonzero because a minimal polynomial has no repeated roots. The extended operation obeys the sum, product, and quotient rules. So, a solution in \(\overline F\) can be differentiated, whether or not it describes a differentiable function of the points.

Suppose such a solution \((y,\gamma)\) to equation~\eqref{eq:relation} exists, and apply partial differentiation \(\partial_{kj}\) to the equation. On the left, the chain rule gives \(f'(y)\,\partial_{kj}y\), where \(\partial_{kj}y\) is the vector of derivatives of the entries of \(y\). On the right, every coefficient \(\gamma_s\) may depend on \(x_{kj}\), while among the vectors \(f(x_s)\), only \(f(x_k)\) does, and its derivative \(\partial_jf(x_k)\) is the \(j\)th column of \(f'(x_k)\). By the product rule,
\[
 f'(y)\,\partial_{kj}y=\sum_{s=1}^r(\partial_{kj}\gamma_s)\,f(x_s)+\gamma_k\,\partial_jf(x_k).
\]
The sum over \(s\) lies in \(L=\Span\{f(x_1),\ldots,f(x_r)\}\), where spans are now taken over \(\overline F\), and the left side lies in \(\operatorname{im}f'(y)\). Since \(\gamma_k\ne0\), solving for the last term shows that the \(j\)th column of \(f'(x_k)\) lies in \(L+\operatorname{im}f'(y)\). Fixing \(k=1\) and letting \(j\) run from \(1\) to \(q\), this implies that every column of \(f'(x_1)\) lies in \(L+\operatorname{im}f'(y)\), so \(\operatorname{im}f'(x_1)\subseteq L+\operatorname{im}f'(y)\). The same holds for \(k=2\). Hence,
\[
 L+\operatorname{im}f'(x_1)+\operatorname{im}f'(x_2)\ \subseteq\ L+\operatorname{im}f'(y) .
\]
The space on the right has dimension at most \(r+q\), because \(L\) is spanned by \(r\) vectors and \(\operatorname{im}f'(y)\) by \(q\) columns. On the other hand, since \(2\le r\le K\le e\), Lemma~\ref{lem:rankbound} applies, so the matrix with columns \(f(x_1),\ldots,f(x_r)\) and the columns of \(f'(x_1)\) and \(f'(x_2)\) has a minor of size \(r+q+1\) that is nonzero at some points. That minor is therefore a nonzero element of \(F\), now with the points treated as symbols. The rank of this matrix is the size of its largest nonzero minor, so it is the same over \(F\) and over \(\overline F\). Hence, the space on the left has dimension at least \(r+q+1\), which is a contradiction. This proves that no such solution to equation~\eqref{eq:relation} exists.

\emph{Step 2.} Let \(E_J\) be the polynomial formed by clearing the denominators in equation~\eqref{eq:relation} for entry \(J\), and let \(E_0\) be a polynomial that collects the requirements that every \(\gamma_k\) and every \(\ell_J(y)\) is nonzero. A solution to equation~\eqref{eq:relation} that satisfies these requirements exists if and only if the system of polynomial equations
\begin{align*}
 E_J&=\ell_J(y)\sum_{k=1}^r\gamma_k\prod_{s\ne k}\ell_J(x_s)-\prod_{s=1}^r\ell_J(x_s)=0\quad\text{for every }J\in\FF,\\
 E_0&=z\prod_{k=1}^r\gamma_k\prod_{J\in\FF}\ell_J(y)-1=0
\end{align*}
has a solution in the unknowns \(y_1,\ldots,y_q\), \(\gamma_1,\ldots,\gamma_r\), and \(z\), where \(z\) is an auxiliary unknown. Note that the equation \(E_0=0\) can be solved for \(z\) exactly when every \(\gamma_k\) and every \(\ell_J(y)\) is nonzero. The coefficients of the system are polynomials in the symbols \(x_{kj}\), and, by Step~1, the system has no solution in \(\overline F\).

The second fact is the weak Nullstellensatz. It says that if a system of polynomial equations with coefficients in a field has no solution in the algebraic closure of that field, then the constant polynomial \(1\) is a combination of the equations. Here, this means that there are polynomials \(g_J\) and \(g_0\) in the unknowns, with coefficients in \(F\), such that
\[
 \sum_{J\in\FF}g_JE_J+g_0E_0=1 .
\]
The coefficients of the \(g_J\) and \(g_0\) are finitely many rational functions of the symbols, each of which is a ratio of two polynomials. The product of their denominators is a nonzero polynomial in the symbols, denoted by \(\Delta\). Multiplying the previous equation by \(\Delta\) gives
\[
 \sum_{J\in\FF}(\Delta g_J)E_J+(\Delta g_0)E_0=\Delta .
\]
This is an identity between polynomials in the symbols and the unknowns, so numbers can be substituted into it. Let \(x_1,\ldots,x_r\in\Omega\) be points with \(\Delta(x_1,\ldots,x_r)\ne0\), and suppose \(y\in\Omega\), so that every \(\ell_J(y)\) is nonzero, and nonzero numbers \(\gamma_1,\ldots,\gamma_r\) satisfy equation~\eqref{eq:relation}. Let \(z=1/\bigl(\prod_k\gamma_k \prod_J\ell_J(y)\bigr)\). Then, every \(E_J\) and \(E_0\) vanishes, so the left side of the identity is zero, while the right side is not. Hence, no such \(y\) and \(\gamma\) exist. This completes the proof of the proposition, since \(\Delta\) is the required polynomial.
\end{proof}

The conclusion of Proposition~\ref{prop:separation} holds wherever a nonzero polynomial in the relative pool utilities does not vanish. As in Section~\ref{sec:rankvar}, this can be turned into a polynomial condition on the utilities. Together with the two conditions of that subsection, that \(W\) is invertible and that the rows of \(D\) are independent, it defines the generic set of Theorem~\ref{thm:identification}. It is the set of positive utility profiles at which the product of the three polynomials, one for each condition, is nonzero. On this set, the data reveal the subspace spanned by \(f(x_1),\ldots,f(x_K)\), these vectors are independent, and the subspace contains no other value of \(f\). Section~\ref{sec:recovery} uses these three facts to recover the parameters.

\begin{remark}[Relation to the Generalized Trisecant Lemma]
Proposition~\ref{prop:separation} also follows from the generalized trisecant lemma in algebraic geometry \citep[Proposition~2.6]{chiantini2002weakly}; see also \citet[Theorem~1.1]{ranestad2026real}. To see the connection, regard the vectors \(f(x)\) as points up to scale, and take the closure of this set. For a closed set of dimension \(d\) in a space of dimension \(n\), under conditions that hold here, the lemma says that the span of \(r\le n-d\) general points of the set contains no other point of the set. Here, \(d=q\) and \(n=m-1\), so for \(r=K\) the bound is exactly \(K\le e\). The proof above does not use this lemma. Instead, it uses the properties of \(f\) in Lemma~\ref{lem:independence}(a) and (b).
\end{remark}

\section{Constructive Recovery and Uniqueness}\label{sec:recovery}

This section proves the remaining assertions of Theorem~\ref{thm:identification}. It provides a constructive procedure that allows the analyst to recover the utilities and the weights. The recovery procedure is valid on the generic utility set constructed in Section~\ref{sec:separation}, for every strictly positive weight vector. This is because the weights enter equation~\eqref{eq:factor} only through the invertible matrix \(\diag(\alpha_1,\ldots,\alpha_K)\), which does not change the row span of \(M\).

There are two main steps in the recovery procedure. The first step involves solving a system of polynomial equations to find the directions of the reciprocal vectors, i.e., the vectors \(d_k\). The second step recovers the exact reciprocal vectors after normalization and uses them to find the weights and the utilities of all alternatives. It is then shown that the recovered representation is unique, i.e., no other representation generates the same data.

\paragraph{Step 1: Find the Reciprocal Directions.} On the generic set of utilities, every vector in the row span of \(M\) can be written as \(h=c^\top M\) for exactly one \(c\in\CC^K\), because \(M\) has rank \(K\) on this set. By Proposition~\ref{prop:separation}, such a vector is a nonzero multiple of a value of \(f\) only if it is a nonzero multiple of one of the rows \(d_1,\ldots,d_K\) of \(D\). So, up to scale, there are exactly \(K\) vectors \(c\) that make \(c^\top M\) a multiple of a value of \(f\), each corresponding to a different type. This step shows how to find them from the data, which then gives each \(d_k\) up to scale.

The key observation is that the entries of \(f(x)\) for nonsingleton sets \(J\) are pinned down by its entries for the empty set and singletons, and any nonzero multiple of \(f(x)\) inherits this property. Formally, let \(h\in\CC^m\) have no zero entry, and write \(h_j\) for \(h_{\{j\}}\). Then, \(h\) is a nonzero multiple of \(f(x)\) for some \(x\in\Omega\) if and only if, for every nonsingleton \(J\in\FF\),
\begin{equation}\label{eq:reciprocal}
 \frac1{h_J}-\frac1{h_\varnothing}
       =\sum_{j\in J}\Bigl(\frac1{h_j}-\frac1{h_\varnothing}\Bigr).
\end{equation}
That is, the reciprocals of \(h\) are additive: the increment from \(\varnothing\) to \(J\) is the sum of the increments of the singletons in \(J\). To see necessity, let \(h=\lambda f(x)\). Then, \(1/h_J=\ell_J(x)/\lambda=(1+\sum_{j\in J}x_j)/\lambda\), so \(1/h_\varnothing=1/\lambda\) and \(1/h_j-1/h_\varnothing=x_j/\lambda\), and equation~\eqref{eq:reciprocal} holds. For sufficiency, let \(\lambda=h_\varnothing\) and \(x_j=(h_\varnothing - h_j)/h_j\). Then, equation~\eqref{eq:reciprocal} gives
\[
 \frac1{h_J}=\frac1{h_\varnothing}+ \sum_{j\in J}\Bigl(\frac1{h_j}-\frac1{h_\varnothing}\Bigr) =\frac1{\lambda}+ \sum_{j\in J}\frac{x_j}{\lambda} =\frac{\ell_J(x)}{\lambda}
\]
for every \(J\in\FF\). Since \(h\) has no zero entry, \(\ell_J(x)=\lambda/h_J=h_\varnothing/h_J\ne0\) for every \(J\in\FF\). Hence, \(x\in\Omega\) and \(h=\lambda f(x)\).

Now let \(h=c^\top M\), so that each entry \(h_J\) is a linear function of the unknown \(c\) with observed coefficients. Multiplying equation~\eqref{eq:reciprocal} by \(h_Jh_\varnothing\prod_{j\in J}h_j\) removes the denominators and gives a polynomial equation in \(c\) that is homogeneous of degree \(|J|+1\). For example, for a pair \(J=\{j,j'\}\), the cleared equation is the cubic
\begin{equation}\label{eq:cubic}
 h_j h_{j'}(h_\varnothing+h_{jj'})
       -h_\varnothing h_{jj'}(h_j+h_{j'})=0 ,
\end{equation}
where \(h_{jj'}\) stands for \(h_{\{j,j'\}}\). There is one such equation for each of the \(e\) nonsingleton sets in \(\FF\), which gives a polynomial system with \(e\) equations. Clearing denominators can introduce solutions at which some \(h_J\) vanishes, which do not correspond to values of \(f\). Hence, any solution at which some \(h_J\) vanishes is discarded. This can be done by adding the equation \(z\prod_{J\in\FF}h_J=1\) to the system, where \(z\) is an auxiliary unknown. Because the cleared equations are homogeneous, solutions come in lines through the origin. By the two preceding paragraphs, the remaining solutions form exactly \(K\) lines. Label them by type, so that for a nonzero vector \(c\) on the \(k\)th line, \(c^\top M\) is a nonzero multiple of \(d_k\).

\paragraph{Step 2: Recover the Weights and the Utilities.} Normalize the true utilities by \(u_k(B)=1\). This is without loss, since each \(u_k\) is determined only up to scale. Then, \(d_k=f(x_k)^\top\), so every row of \(D\) has entry one at \(\varnothing\). Collect the weights and the base utilities in the \(K\times K\) matrix
\[
 T=W\diag(\alpha_1,\ldots,\alpha_K),\quad \text{where} \quad T_{ik}=\alpha_k u_k(b_i).
\]
The factorization~\eqref{eq:factor} reads \(M=TD\), and \(T\) is invertible on the generic set.

On the \(k\)th solution line of Step~1, choose the vector \(c_k\) for which the entry of \(c_k^\top M\) at \(\varnothing\) equals one. Since \(c_k^\top M\) is a multiple of \(d_k\), and \(d_k\) has entry one at \(\varnothing\), this gives \(c_k^\top M=d_k\). Let \(C\) be the \(K\times K\) matrix with rows \(c_1^\top,\ldots,c_K^\top\). Then,
\[
 CM=D, \quad \text{and hence} \quad CTD=D .
\]
The rows of \(D\) are independent, so \((CT-I_K)D=0\) implies \(CT=I_K\). Therefore,
\begin{equation}
 T=C^{-1}.
\end{equation}
The matrix \(C\) is computed from the data, so \(T\) is recovered.

Since \(\sum_{i=1}^Ku_k(b_i)=u_k(B)=1\), the entries in column \(k\) of \(T\) sum to \(\alpha_k\). Hence,
\begin{equation}\label{eq:weights}
 \alpha_k=\sum_{i=1}^K T_{ik}, \quad \text{and} \quad u_k(b_i)=T_{ik}/\alpha_k.
\end{equation}

It remains to recover the utilities of the alternatives outside \(B\). The matrix \(C\) applies to every menu in \(\DD\), not only to the menus used to compute it. For such a menu \(S\), the model gives \(\rho(b_i,S)=\sum_{s=1}^KT_{is}/u_s(S)\). Define
\[
 \widehat h_k(S)=\sum_{i=1}^K C_{ki}\,\rho(b_i,S)
 \quad\text{for every }S\in\DD.
\]
Since \(C\) is computed from the data and the choice probabilities \(\rho(b_i,S)\) are observed, \(\widehat h_k(S)\) is also computed from the data. For a menu \(S=B\cup P_J\) with \(J\in\FF\), it coincides with the entry of \(c_k^\top M\) at \(J\). Substituting the model in the expression and exchanging the two sums gives
\[
 \widehat h_k(S)=\sum_{i=1}^K C_{ki}\sum_{s=1}^K\frac{T_{is}}{u_s(S)}
 =\sum_{s=1}^K\frac1{u_s(S)}\Bigl(\sum_{i=1}^K C_{ki}T_{is}\Bigr)
 =\frac1{u_k(S)},
\]
where the last step uses the identity \(CT=I_K\). Applying this to the menu \(S=B\cup\{t\}\) and using \(u_k(S)=u_k(B)+u_k(t)=1+u_k(t)\) gives
\begin{equation}\label{eq:outside}
 u_k(t)=\frac1{\widehat h_k(B\cup\{t\})}-1
 \quad\text{for every }t\notin B.
\end{equation}
This completes the recovery of all the utilities and weights from the data.

\paragraph{Uniqueness.} Suppose there exists another representation with \(K\) types that generates the same data, whose utilities need not belong to the generic set. Normalize its utilities on \(B\) as well. Then, \(M=T'D'\), where \(T'\) and \(D'\) are the matrices associated with this alternative representation. Since the true utilities are in the generic set, \(M\) has rank \(K\). Hence, \(M=T'D'\) implies that \(T'\) is invertible and the rows of \(D'\) are independent. The rows of \(D'\) therefore span the row span of \(M\), which is the span of \(f(x_1),\ldots,f(x_K)\), where \(x_1,\ldots,x_K\) are the pool utility vectors of the true types. Each row of \(D'\) is a value of \(f\) in that span, so, by Proposition~\ref{prop:separation}, it is one of \(f(x_1),\ldots,f(x_K)\). In addition, since the rows of \(D'\) are independent, each row corresponds to a distinct type. After relabeling the types, \(D'=D\).

Lastly, from \(TD=T'D\) and the independence of the rows of \(D\), it follows that \(T=T'\). Equation~\eqref{eq:weights} then gives the same weights and base utilities, and equation~\eqref{eq:outside} gives the same utilities for every other alternative. Hence, the two representations are the same. This completes the proof of Theorem~\ref{thm:identification}.

The next example illustrates the recovery procedure.

\begin{example}[Recovery with Three Types]
This example carries out the two steps for the case \(K=q=3\) using the pair design of Corollary~\ref{cor:pairdesign}. Let \(B=\{b_1,b_2,b_3\}\) and \(P=\{p_1,p_2,p_3\}\), so \(N=6\). Write each utility function as (base; pool), and let
\[
\begin{aligned}
 u_1&=\bigl(2,1,1;\,8,8,12\bigr),\\
 u_2&=\bigl(1,2,1;\,8,12,4\bigr),\\
 u_3&=\bigl(1,1,2;\,4,4,12\bigr),
\end{aligned}
\qquad\qquad
 \alpha=\bigl(1/2,\,1/3,\,1/6\bigr).
\]
The analyst observes the choice probabilities of \(b_1,b_2,b_3\) on seven menus: the base menu \(B\), the three menus \(B\cup\{p_j\}\), and the three menus \(B\cup\{p_j,p_{j'}\}\). Thus, \(\FF=\{\varnothing,1,2,3,12,13,23\}\), where \(12\) stands for \(\{1,2\}\). Hence, \(m=7\) and \(e=3=K\). The choice probabilities form the \(3\times7\) matrix \(M\). Its column for \(\varnothing\), which lists the choice probabilities on the base menu, is
\[
 \bigl(3/8,\ 1/3,\ 7/24\bigr)^\top .
\]
We can verify that \(M\) has rank three and that the base utilities of the three types are linearly independent.

\emph{Step 1.} Let \(c=(c_1,c_2,c_3)\) and \(h=c^\top M\). Each entry of \(h\) is a linear expression in \(c\) with coefficients from the corresponding column of \(M\). There are three pairs, and each pair has its associated polynomial equation. For the pair \(\{1,2\}\), equation~\eqref{eq:cubic} reads
\[
 h_1h_2\,(h_\varnothing+h_{12})=h_\varnothing h_{12}\,(h_1+h_2),
\]
where
\begin{align*}
 h_\varnothing&=\frac{9\,c_1+8\,c_2+7\,c_3}{24}, &
 h_1&=\frac{19\,c_1+17\,c_2+16\,c_3}{144},\\[2pt]
 h_2&=\frac{6\,c_1+5\,c_2+5\,c_3}{48}, &
 h_{12}&=\frac{7\,c_1+6\,c_2+6\,c_3}{90}.
\end{align*}
Hence, each side of the above equation is a product of three linear expressions, which gives a homogeneous cubic in \(c\). If \(c\) solves it, so does every multiple of \(c\), and hence only the direction of \(c\) matters. The pairs \(\{1,3\}\) and \(\{2,3\}\) give two more homogeneous cubics in the same way. A direction has two free coordinates, so the system has three equations in two unknowns. Solving it gives exactly three solution lines spanned by
\[
 \bigl(3,-1,-1\bigr),\qquad
 \bigl(-1,3,-1\bigr),\qquad
 \bigl(-1,-1,3\bigr).
\]
For example, at the first solution, \(h_\varnothing=1/2\), \(h_1=1/6\), \(h_2=1/6\), and \(h_{12}=1/10\), and both sides of the equation for the pair \(\{1,2\}\) equal \(1/60\). On each line, every entry of \(h\) is nonzero, so no solution is discarded.

Recall from Section~\ref{sec:separation} that, for a nonzero \(c\), the vector \(c^\top M\) is a multiple of \(d_k\) exactly when \(c\) is orthogonal to the base utilities of every other type. If the base utilities were known, the three solutions could be found directly from this condition. For example, the first solution \((3,-1,-1)\) is orthogonal to the base utilities \((1,2,1)\) of type~2 and \((1,1,2)\) of type~3, so it corresponds to type~1. In the same way, the second solution corresponds to type~2 and the third to type~3. The analyst does not know the utilities, and Step~1 finds the same three vectors from the observed data alone.

\emph{Step 2.} For the three solutions above, \(h_\varnothing\), which is the entry of \(c^\top M\) at \(\varnothing\), equals \(1/2\), \(1/3\), and \(1/6\), respectively. Divide each solution \(c\) by this number, which normalizes the utility of the base menu to one. Collecting the normalized solution vectors as rows gives us the matrix \(C\), and \(T\) can be computed as the inverse of \(C\). We get
\[
 C=
 \begin{pmatrix}
 6&-2&-2\\
 -3&9&-3\\
 -6&-6&18
 \end{pmatrix}
 \quad \text{and} \quad
 T=\frac1{24}
 \begin{pmatrix}
 6&2&1\\
 3&4&1\\
 3&2&2
 \end{pmatrix}.
\]

The columns of \(T\) sum to \(1/2\), \(1/3\), and \(1/6\). By equation~\eqref{eq:weights} these are the weights. Dividing each column by its sum gives the base utilities
\[
 \bigl(1/2,\,1/4,\,1/4\bigr),\qquad
 \bigl(1/4,\,1/2,\,1/4\bigr),\qquad
 \bigl(1/4,\,1/4,\,1/2\bigr),
\]
which are the true base utilities with \(u_k(B)\) normalized to one. For the pool alternatives, the entries of row \(k\) of \(D=CM\) at the singletons are \(1/(1+x_{kj})\). Calculating these entries and solving for the relative pool utilities, we get
\[
 x_1=\bigl(2,2,3\bigr),\qquad
 x_2=\bigl(2,3,1\bigr),\qquad
 x_3=\bigl(1,1,3\bigr).
\]
These are again the true pool utilities with \(u_k(B)\) normalized to one. This completes the recovery procedure.
\end{example}

\section{Discussion}\label{sec:discussion}

This section discusses three issues related to Theorem~\ref{thm:identification}. Section~\ref{sec:sharp} asks whether the condition \(e\ge K\) can be weakened. Section~\ref{sec:number} addresses the case in which the number of types \(K\) is unknown. Section~\ref{sec:larger} shows how allowing larger pool subsets, instead of only pairs as in Corollary~\ref{cor:pairdesign}, can reduce the number of alternatives needed for identification.

\subsection{Sharpness}\label{sec:sharp}

Theorem~\ref{thm:identification} requires \(\FF\) to have \(e\ge K\) nonsingleton members. This subsection asks whether this condition can be weakened. The main result, Proposition~\ref{prop:sharp}, shows that the answer is negative. In particular, if \(e\le K-2\), then, for every family \(\FF\), almost every mixture is not identified, and if \(e=K-1\), then there are families for which an open set of mixtures is not identified. The result also shows that there are families with \(e\ge K\) for which some mixtures with distinct types are not identified, and hence generic identification in Theorem~\ref{thm:identification} cannot be strengthened to identification for all utilities.

Throughout, I assume that the observed data are as in Theorem~\ref{thm:identification}, which requires only the choice probabilities of the base alternatives.

Recall the intuition for the requirement \(e\ge K\) in Section~\ref{sec:identification}. Each nonsingleton member of \(\FF\) gives one equation in \(K-1\) unknown coefficients, and there are strictly more equations than unknowns exactly when \(e\ge K\). If \(e\le K-2\), there are fewer equations than unknowns, which suggests that generic identification is not possible. If \(e=K-1\), there are as many equations as unknowns, and this count alone does not tell whether generic identification holds. The next example provides a mixture with \(e=K-1\) that is not identified. Proposition~\ref{prop:sharp} builds on this example and shows that generic identification fails for some families with \(e=K-1\).

\begin{example}[Non-Identification with Two Types]\label{ex:two}
Let \(K=2\), \(B=\{b_1,b_2\}\), and \(P=\{p_1,p_2\}\), so \(N=4\). The analyst observes the choice probabilities of \(b_1,b_2\) on all four menus containing \(B\). Thus, \(\FF=\{\varnothing,\{1\},\{2\},\{1,2\}\}\) and \(e=1=K-1\). Write each utility function as (base; pool), and consider the two mixtures
\[
\begin{alignedat}{3}
 u_1&=\bigl(\tfrac12,\tfrac12;2,2\bigr),&\quad
 u_2&=\bigl(\tfrac14,\tfrac34;3,4\bigr),&\quad
 \alpha&=\bigl(\tfrac12,\tfrac12\bigr)\quad\text{and}\\[4pt]
 u'_1&=\bigl(\tfrac5{12},\tfrac7{12};2,2\bigr),&\quad
 u'_2&=\bigl(\tfrac14,\tfrac34;5,14\bigr),&\quad
 \alpha'&=\bigl(\tfrac34,\tfrac14\bigr).
\end{alignedat}
\]
In both mixtures, the utilities are normalized by \(u_k(B)=1\). We can verify that the two mixtures generate the same choice probabilities of the base alternatives on all four menus, and hence the two mixtures cannot be distinguished from these data. If the choice probabilities of the pool alternatives were also observed, the two mixtures could be distinguished. For instance, \(p_1\) is chosen from the menu \(B\cup P\) with probability \(31/80\) under the first mixture and \(29/80\) under the second. These probabilities, however, are not part of the data in Theorem~\ref{thm:identification}.
\end{example}

This example can be generalized as follows. Let \(d_1\), \(d_2\), and \(d_\ast\) be the values of \(f\) at the pool utilities \((2,2)\), \((3,4)\), and \((5,14)\), respectively, given in Table~\ref{tab:two}.

\begin{table}[ht]
\centering
\begin{tabular}{lcccc}
\toprule
 & \(\varnothing\) & \(\{1\}\) & \(\{2\}\) & \(\{1,2\}\)\\
\midrule
\(d_1\), pool utilities \((2,2)\) & \(1\) & \(\tfrac13\) & \(\tfrac13\) & \(\tfrac15\)\\[2pt]
\(d_2\), pool utilities \((3,4)\) & \(1\) & \(\tfrac14\) & \(\tfrac15\) & \(\tfrac18\)\\[2pt]
\(d_\ast\), pool utilities \((5,14)\) & \(1\) & \(\tfrac16\) & \(\tfrac1{15}\) & \(\tfrac1{20}\)\\
\bottomrule
\end{tabular}
\caption{The values of \(f\) at the pool utilities in Example~\ref{ex:two}.}
\label{tab:two}
\end{table}

Note that each entry of \(d_2\) is the average of the corresponding entries of \(d_1\) and \(d_\ast\), so we can write \(d_2=(d_1+d_\ast)/2\). Let \(T_{\cdot k}\) denote the \(k\)th column of \(T\). If the observed data in the example are generated by the first mixture, then, substituting the expression for \(d_2\), we get
\[
 M=TD=T_{\cdot1}d_1+T_{\cdot2}d_2 = \Bigl(T_{\cdot1}+\frac12T_{\cdot2}\Bigr)d_1+\frac12T_{\cdot2}\,d_\ast=T'D',
\]
where \(T'\) is the matrix with columns \(T_{\cdot1}+T_{\cdot2}/2\) and \(T_{\cdot2}/2\), and \(D'\) is the matrix with rows \(d_1\) and \(d_\ast\). Hence, the observed data can also be generated by a mixture of two types whose matrices are \(T'\) and \(D'\). In the example above, this is the second mixture. Note that the key to the argument is that the pool utilities in the first mixture are \((2,2)\) and \((3,4)\). Once that holds, irrespective of the base utilities and the weights, we can construct another mixture that generates the same data. In the language of Section~\ref{sec:separation}, the subspace spanned by \(d_1\) and \(d_2\) contains a third value of \(f\). Proposition~\ref{prop:separation} excludes this for generic utilities when \(e\ge K\).

The next proposition expands on this example and shows that the condition \(e\ge K\) cannot be weakened in general.

\begin{proposition}[Sharpness]\label{prop:sharp}
Let \(K\ge2\), and let the observed data be as in Theorem~\ref{thm:identification}. Call a pair \(\{j,j'\}\) in \(\FF\) \emph{private} if neither \(j\) nor \(j'\) belongs to another nonsingleton member of \(\FF\). Then, the following hold.
\begin{enumerate}[label=(\alph*),nosep]
\item For every family \(\FF\) with \(e\le K-2\), the Luce mixture with \(K\) types is not identified outside a proper algebraic subset of the space of utilities and weights.
\item For every family \(\FF\) that contains a private pair, there are Luce mixtures with distinct types that are not identified.
\item There is a family \(\FF\) with \(e=K-1\) such that, when \(N=K+q\), the Luce mixture with \(K\) types is not identified on a nonempty open set of utilities and weights.
\end{enumerate}
\end{proposition}
\begin{proof}
Normalize the utilities by \(u_k(B)=1\). A \emph{parameter vector} lists the normalized utilities and the weights of a mixture. Let \(\Phi\) be the map that sends a parameter vector to its data. Its entries are rational functions of the parameters, and their denominators are positive. The Jacobian of \(\Phi\) is its matrix of partial derivatives.

Suppose first that \(N=K+q\), so that every alternative belongs to the base or to the pool. The matrix \(M\) has \(K\) rows and \(q+e+1\) columns, and its column for \(\varnothing\) sums to one. So, the data have \(K(q+e+1)-1\) free values. The parameters are \(K\) utility functions on \(K+q\) alternatives and \(K\) weights. Since each utility function is normalized and the weights sum to one, this gives \(K(K+q)-1\) free parameters. Hence, the number of free parameters minus the number of free data values is \(K(K-e-1)\). If \(N>K+q\), each alternative \(t\) outside \(B\cup P\) adds \(K\) parameters, the utilities \(u_k(t)\), and \(K\) data values, the choice probabilities of the base alternatives on \(B\cup\{t\}\). Therefore, the difference between the two counts is the same for every \(N\ge K+q\).

(a) By the count above, there are strictly more free parameters than free data values, since \(e\le K-2\). The rank of the Jacobian is at most the number of free data values. It is maximal where at least one of its minors of the corresponding size is nonzero. After clearing the denominators, these minors can be written as polynomials in the parameters, and at least one minor with the size corresponding to the maximal rank is not identically zero. Hence, outside a proper algebraic subset, the rank is maximal and constant near each point. Let \(\theta\) be a parameter vector outside this algebraic subset. The constant-rank theorem states that, near \(\theta\), the parameter vectors with the same data as \(\theta\) form a smooth surface whose dimension is the number of free parameters minus the rank. This dimension is at least \(K(K-e-1)>0\), so the surface contains a continuum of parameter vectors close to \(\theta\). Since \(\theta\) has finitely many relabelings, some of these parameter vectors are not relabelings of \(\theta\). Hence, the Luce mixture is not identified outside this algebraic subset of utilities and weights.

(b) After relabeling, we can assume that the private pair is \(\{1,2\}\). Consider a mixture in which types \(1\) and \(2\) have utilities \((2,2)\) and \((3,4)\) on the pool alternatives \((p_1,p_2)\) and the same utility for every alternative outside \(B\cup\{p_1,p_2\}\). Let \(d_\ast\) be the reciprocal vector of a type that has utilities \((5,14)\) on \((p_1,p_2)\) and agrees with the first two types on every alternative outside \(B\cup\{p_1,p_2\}\). Compare \(d_1\), \(d_2\), and \(d_\ast\) entry by entry. For a set \(J\in \FF\) that contains neither \(1\) nor \(2\), the three entries are equal. This is because the menu \(B\cup P_J\) contains neither \(p_1\) nor \(p_2\), and the utilities are normalized by \(u_k(B)=1\). Since the pair \(\{1,2\}\) is private, the only remaining members of \(\FF\) are \(\{1\}\), \(\{2\}\), and \(\{1,2\}\). The utilities of \(p_1\) and \(p_2\) are those of Example~\ref{ex:two}, so the entries of \(d_1\), \(d_2\), and \(d_\ast\) for these three sets are those in Table~\ref{tab:two}. Hence, in every entry, \(d_2\) is the average of \(d_1\) and \(d_\ast\). As in the argument following Example~\ref{ex:two},
\[
 M=TD = \sum_{k=1}^KT_{\cdot k}\,d_k
 =\bigl(T_{\cdot1}+\tfrac12T_{\cdot2}\bigr)d_1
 +\tfrac12T_{\cdot2}\,d_\ast+\sum_{k\ge3}T_{\cdot k}\,d_k =T'D',
\]
where \(T'\) is obtained from \(T\) by replacing its first two columns with \(T_{\cdot1}+T_{\cdot2}/2\) and \(T_{\cdot2}/2\), and \(D'\) is obtained from \(D\) by replacing \(d_2\) with \(d_\ast\). Since the columns of \(T'\) are positive, we can define weights and base utilities from them by equation~\eqref{eq:weights}. This gives another Luce mixture that generates the same matrix \(M\). On a menu \(B\cup\{t\}\) with \(t\) outside the pool, types \(1\) and \(2\) and the new type have the same utility for \(t\), so the choice probabilities of the base alternatives on these menus are also unchanged. Hence, the two mixtures generate the same data. The two mixtures are not equivalent whenever no type of the original mixture has reciprocal vector \(d_\ast\). Therefore, choosing the remaining types so that their reciprocal vectors are distinct from one another and from \(d_1\), \(d_2\), and \(d_\ast\) proves the claim.

(c) By the count above, when \(e=K-1\) and \(N=K+q\), there are as many free parameters as free data values, and, after normalization, \(\Phi\) maps an open set of a space of dimension \(K(K+q)-1\) into a space of the same dimension, so its Jacobian is a square matrix.

The proof has four steps. Step~1 shows that it is enough to find two parameter vectors that generate the same data and are not relabelings of each other, as long as the Jacobian is invertible at both. Step~2 constructs two such parameter vectors, and the last two steps verify the condition on the Jacobian.

\emph{Step 1.} Suppose \(\theta\) and \(\theta'\) are two parameter vectors such that \(\Phi(\theta)=\Phi(\theta')\), \(\theta'\) is not a relabeling of \(\theta\), and the Jacobian is invertible at both. By the inverse function theorem, there are neighborhoods \(V\) and \(V'\) of \(\theta\) and \(\theta'\), respectively, such that \(\Phi\) maps each bijectively onto an open set containing \(\Phi(\theta)=\Phi(\theta')\). Since \(\theta\) has finitely many relabelings and \(\theta'\) is not one of them, the neighborhoods can be chosen so small that \(V'\) contains no relabeling of a point of \(V\). The points of \(V\) that are mapped into \(\Phi(V')\) form an open set that contains \(\theta\). Every mixture in this set generates the same data as some mixture in \(V'\), and the two mixtures are not relabelings of each other. Hence, identification fails on this open set. Since a nonempty open set is not contained in a proper algebraic subset, this implies that generic identification cannot be achieved. The rest of the proof constructs a family \(\FF\) with \(e=K-1\) and two parameter vectors that satisfy the requirements in this step.

\emph{Step 2.} Let the pool \(P\) have \(q=2(K-1)\) alternatives, and partition them into pairs \(E_1,\ldots,E_{K-1}\). Let \(\FF\) consist of \(\varnothing\), the singletons, and these pairs. Then, the only nonsingleton members of \(\FF\) are these pairs, so \(e=K-1\). In addition, the pairs are disjoint, so every pair is private. For notational convenience, index the types in this proof by \(0,\ldots,K-1\) instead of \(1,\ldots,K\), and normalize \(u_k(B)=1\).

The construction of the two parameter vectors is as follows. For \(\theta\), type \(0\) has utilities \((2,2)\) on every pair in the partition. Type \(k\ge1\) has utilities \((3,4)\) on \(E_k\) and \((2,2)\) on every other pair. Choose any weights and any base utilities for which \(W\) is invertible, and let \(\theta\) be the parameter vector corresponding to this mixture. The pool utilities of types \(0\) and \(1\) differ only on the private pair \(E_1\), with the same utilities as in part (b), so the construction there applies. The vector \(d_\ast=2d_1-d_0\) is the reciprocal vector of a type with utilities \((5,14)\) on \(E_1\) and \((2,2)\) elsewhere. To construct \(\theta'\), follow the steps in part (b) to replace type \(1\) by this type, and use the corresponding matrix \(T'\) to define the weights and the base utilities. The pool utilities of the other types are unchanged. By part (b), \(\theta\) and \(\theta'\) generate the same data. The mixture \(\theta'\) is not a relabeling of \(\theta\), because no type of \(\theta\) has utility \(5\) for a pool alternative. Also note that the matrix \(T\) is invertible, since \(W\) is invertible and the weights are positive, and so is \(T'\), as its columns are obtained from those of \(T\) by an invertible change. This fact will be used in Step~4.

\emph{Step 3.} First, I show that the reciprocal vectors \(d_0,d_1,\ldots,d_{K-1}\) of the types of the mixture \(\theta\) are linearly independent. To see this, note that, for \(k\ge1\), the vector \(d_k-d_0\) is zero except in the entries for the pair \(E_k\) and its two singletons. Since the pairs are disjoint, the nonzero entries are in different columns for different \(k\). Hence, the vectors \(d_k-d_0\) are independent. In addition, \(d_0\) has entry one at \(\varnothing\), while each \(d_k-d_0\) has entry zero there, so \(d_0,d_1,\ldots,d_{K-1}\) are independent. Under the normalization \(u_k(B)=1\), every reciprocal vector has entry one at \(\varnothing\). Therefore, each vector in the span of \(d_0,d_1,\ldots,d_{K-1}\) with entry one at \(\varnothing\) can be written as
\[
 h(\tau)=d_0+\sum_{k=1}^{K-1}\tau_k\,(d_k-d_0)
\]
for a unique \(\tau=(\tau_1,\ldots,\tau_{K-1})\).

For the parameter vector \(\theta\), the reciprocal vector of type \(0\) has all coordinates of \(\tau\) equal to zero, and that of type \(k\ge1\) has \(\tau_k=1\) and all other coordinates zero. For the parameter vector \(\theta'\), the reciprocal vector of type \(1\) is \(d_\ast=2d_1-d_0\), which has \(\tau_1=2\) and all other coordinates zero, and those of the remaining types are the same as in \(\theta\). Since \(d_1\) is the average of \(d_0\) and \(d_\ast\), the reciprocal vectors of \(\theta'\) span the same space as those of \(\theta\).

Next, consider the three entries of \(h(\tau)\) for \(E_k\) and its two singletons. Since the vector \(d_s-d_0\) is zero in these entries for all \(s\neq k\), these entries of \(h(\tau)\) depend on \(\tau_k\) only. Recall that, on \(E_k\), types \(0\) and \(k\) have the same utilities as types \(1\) and \(2\) in Example~\ref{ex:two}, respectively. Hence, by Table~\ref{tab:two}, the entries of \(h(\tau)\) for the two singletons and for the pair are
\[
 \frac{4-\tau_k}{12},\qquad \frac{5-2\tau_k}{15},\qquad \frac{8-3\tau_k}{40}.
\]
Substituting these into the left side of the pair cubic \eqref{eq:cubic}, with \(h_\varnothing=1\), gives an expression proportional to
\[
 \tau_k(\tau_k-1)(\tau_k-2).
\]
Hence, \(h(\tau)\) satisfies the cubic for \(E_k\) exactly when \(\tau_k\in\{0,1,2\}\). In particular, at every reciprocal vector of \(\theta\) and of \(\theta'\), each coordinate \(\tau_k\) is a root of this cubic.

\emph{Step 4.} To conclude the proof, it remains to show that the Jacobian of \(\Phi\) is invertible at \(\theta\) and \(\theta'\), or, equivalently, that it sends no nonzero vector to the zero vector. The following argument is for \(\theta\), and the same argument also applies to \(\theta'\) with the same coordinates \(\tau\), since the two mixtures have the same row space.

Consider a smooth curve of normalized parameter vectors through \(\theta\), and let \(\delta T\), \(\delta D\), and \(\delta M\) denote the derivatives of \(T\), \(D\), and \(M=TD\) along the curve at \(\theta\). We need to show that if \(\delta M=0\), then the parameters do not move to first order. By the product rule, \(\delta M=0\) implies \((\delta T)D+T(\delta D)=0\). By Step~2, \(T\) is invertible, and hence \(\delta D=-T^{-1}(\delta T)D\). Therefore, each row of \(\delta D\) is a linear combination of the rows of \(D\). Its entry at \(\varnothing\) is zero, because every row of \(D\) has entry one at \(\varnothing\) all along the curve. A combination of \(d_0,\ldots,d_{K-1}\) with entry zero at \(\varnothing\) has coefficients that sum to zero, so it can be written as \(\sum_s\sigma_s(d_s-d_0)\). Thus, for each type \(k\), the row \(\delta d_k\) of \(\delta D\) equals \(\sum_s\sigma_s(d_s-d_0)\) for some \(\sigma=(\sigma_1,\ldots,\sigma_{K-1})\), which may depend on \(k\).

On the other hand, each row \(d_k\) of \(D\) is a value of \(f\) all along the curve, so it satisfies the pair cubic \eqref{eq:cubic} for every \(E_s\) all along the curve. Since the cubic equals zero all along the curve, its derivative at \(d_k\) in the direction \(\delta d_k\) is zero. By Step~3, \(d_k=h(\tau)\) with \(\tau_s\in\{0,1,2\}\). By the previous paragraph, moving \(d_k\) in the direction \(\delta d_k\) changes \(\tau\) at the rate \(\sigma\). The cubic for \(E_s\) in Step~3 is proportional to the function \(\tau_s(\tau_s-1)(\tau_s-2)\) of \(\tau_s\) alone, so its derivative in the direction \(\delta d_k\) is proportional to \(\sigma_s\) times the derivative of this function at \(\tau_s\), which equals \(2\), \(-1\), or \(2\) at \(\tau_s=0,1,2\). Since none of these values is zero and the derivative of the cubic is zero, \(\sigma_s=0\) for every \(s\), and hence \(\delta d_k=0\).

Since this holds for every type \(k\), \(\delta D=0\). This then implies \((\delta T)D=0\), and since the rows of \(D\) are linearly independent by Step~3, we have \(\delta T=0\). The singleton entries of \(D\) determine the pool utilities, and \(T\) determines the weights and the base utilities by equation~\eqref{eq:weights}. Hence, no parameter moves to first order, and the Jacobian is invertible at \(\theta\) and, by the same argument, at \(\theta'\). By Step~1, this completes the proof.
\end{proof}

Building on Example~\ref{ex:two}, the construction in part (c) provides two mixtures that generate the same data. In Step~2 of the proof, the mixture \(\theta'\) is obtained from \(\theta\) by replacing the utilities of one type on the private pair \(E_1\). Since there are \(K-1\) private pairs in the family \(\FF\) used in the proof, the same replacement can be made on any subset of these pairs, with each choice providing a different mixture that generates the same data as \(\theta\). Hence, for this family, we can construct at least \(2^{K-1}\) mixtures that generate these data, no two of which are equivalent. Also note that the proposition concerns the data in Theorem~\ref{thm:identification}, which record only the choice probabilities of the base alternatives. As Example~\ref{ex:two} illustrates, two mixtures that generate the same such data may still differ in the choice probabilities of the pool alternatives.

\subsection{Unknown Number of Types}\label{sec:number}

Theorem~\ref{thm:identification} takes the number of types \(K\) as known. This subsection shows that, when \(K\) is not known, it can be partially inferred from the rank of a matrix of observed choice probabilities. Once \(K\) is inferred, the mixture can be recovered as in Section~\ref{sec:recovery}.

Note that the factorization in equation~\eqref{eq:factor} does not require the base to have exactly \(K\) alternatives. Let \(Y\subseteq X\) be any nonempty set of alternatives, which plays the role of the base, and let the pool consist of all the remaining alternatives, so that \(P=X\setminus Y\) and \(q=N-|Y|\). Suppose the analyst observes the choice probabilities of the alternatives in \(Y\) on every menu \(Y\cup P_J\), where \(J\subseteq[q]=\{1,\ldots,q\}\). Let \(M_Y\) be the matrix that collects these choice probabilities, with one row for each alternative in \(Y\) and one column for each \(J\subseteq[q]\). Thus, \(M_Y\) has \(|Y|\) rows and \(2^q\) columns. As in equation~\eqref{eq:factor}, for a Luce mixture with \(K\) types,
\[
 M_Y=W_Y\diag(\alpha_1,\ldots,\alpha_K)\,D_Y ,
\]
where \(W_Y\) is the \(|Y|\times K\) matrix of the utilities of the alternatives in \(Y\), and \(D_Y\) is the \(K\times2^q\) matrix of the reciprocals \(1/u_k(Y\cup P_J)\).

Since \(W_Y\) has \(K\) columns, the rank of \(M_Y\) is at most \(K\). In addition, the rank of \(M_Y\) cannot exceed the number of its rows or the number of its columns. Let \(r_Y=\min\{|Y|,2^q\}\). Then, the rank of \(M_Y\) is at most \(\min\{K,r_Y\}\). The next proposition shows that, generically, the rank is equal to this bound.

\begin{proposition}[Generic Rank]\label{prop:rank}
Let \(K\ge1\), and let \(M_Y\) and \(r_Y\) be as above. Then, the following hold.
\begin{enumerate}[label=(\alph*),nosep]
\item If \(K\le r_Y\), then \(\rank M_Y=K\) for generic utilities and every strictly positive weight vector.
\item If \(K>r_Y\), then \(\rank M_Y=r_Y\) outside a proper algebraic subset of the space of utilities and weights.
\end{enumerate}
\end{proposition}
\begin{proof}
(a) Since \(K\le r_Y\), we have \(K\le |Y|\) and \(K\le 2^q\). If \(K=1\), then the rank of \(M_Y\) is at most one. Since every entry of \(M_Y\) is positive, the rank equals one. Next, let \(K\ge2\). As in Section~\ref{sec:separation}, row \(k\) of \(D_Y\) is a nonzero multiple of \(f(x_k)\), where \(x_k\) lists the pool utilities of type \(k\) relative to \(u_k(Y)\), and \(\FF\) is now the family of all subsets of \([q]\). This family has \(m=2^q\) members, and it contains the empty set and all singletons. Since \(K\le m\), Lemma~\ref{lem:independence}(c) applies with \(r=K\). Hence, there is a nonzero polynomial in the relative pool utilities such that the rows of \(D_Y\) are linearly independent outside the zero set of this polynomial. In addition, the matrix \(W_Y\) has rank \(K\) whenever one of its \(K\times K\) minors is nonzero. Following the same argument as in Section~\ref{sec:rankvar}, each of these minors is a nonzero polynomial in the utilities of the alternatives in \(Y\). As in that section, we can construct a single proper algebraic subset of utility profiles such that, outside this subset, the rows of \(D_Y\) are independent and the rank of \(W_Y\) is \(K\). Since the weights are strictly positive, the matrix \(W_Y\diag(\alpha_1,\ldots,\alpha_K)\) then also has rank \(K\). Hence, \(M_Y\) is the product of a matrix with \(K\) independent columns and a matrix with \(K\) independent rows, so it has rank \(K\).

(b) Recall that the rank of \(M_Y\) is at most \(r_Y\). Hence, it is enough to find a nonzero polynomial in the utilities and the weights such that some \(r_Y\times r_Y\) minor of \(M_Y\) is nonzero outside the zero set of this polynomial. By part (a) with \(r_Y\) in place of \(K\), there is a Luce mixture with \(r_Y\) types for which \(M_Y\) has rank \(r_Y\). Hence, some \(r_Y\times r_Y\) minor of \(M_Y\) is nonzero at this mixture. Next, since \(K>r_Y\), we can add \(K-r_Y\) types with arbitrary utilities to this mixture. Assign the new types small positive weights, and scale down the weights of the original types so that the weights sum to one. As the weights of the new types tend to zero, \(M_Y\) converges to the matrix of the original mixture. Hence, by continuity, the same minor is nonzero at a Luce mixture with \(K\) types in which the weights of the new types are small enough. Following the same argument as in the proof of Lemma~\ref{lem:independence}(c), multiplying this minor by its denominators gives a nonzero polynomial in the utilities and the weights that vanishes exactly where the minor does. Thus, the rank of \(M_Y\) equals \(r_Y\) outside the zero set of this polynomial.
\end{proof}

Part (a) of the proposition holds for generic utilities and every strictly positive weight vector, as in Theorem~\ref{thm:identification}. Part (b) holds generically in the utilities and the weights jointly, which is the weaker notion of genericity mentioned in Section~\ref{sec:identification}.

Proposition~\ref{prop:rank} can be used to partially infer the number of types as follows. First, since the rank of \(M_Y\) is at most \(K\) for every Luce mixture with \(K\) types, no mixture with fewer types than the rank of \(M_Y\) can generate the data. Hence, the rank is always a lower bound on the number of types. Second, suppose the data are generated by a Luce mixture with \(K\) types, where \(K\) is not known. By the proposition, the rank of \(M_Y\) equals \(\min\{K,r_Y\}\) generically in the utilities and the weights. Therefore, if the observed rank is strictly less than \(r_Y\), then, generically, it equals the number of types. If the observed rank equals \(r_Y\), we can only conclude that there are at least \(r_Y\) types. Once \(K\) is inferred, the mixture can be recovered as in Section~\ref{sec:recovery} from a base with \(K\) alternatives, provided that the domain for this base satisfies the condition in Theorem~\ref{thm:identification}.

Lastly, note that Theorem~\ref{thm:identification} concerns representations with exactly \(K\) types. A Luce mixture with \(K\) types also has representations with more types. For example, splitting one type into two identical copies that share its weight does not change any choice probability. Since the rank is a lower bound on the number of types, the number of types inferred from the rank is, generically, the smallest number of types that can generate the data.

\subsection{The Menu-Size Tradeoff}\label{sec:larger}

Corollary~\ref{cor:pairdesign} uses a family \(\FF\) whose nonsingleton members are pairs. Theorem~\ref{thm:identification}, however, allows nonsingleton members of any size. This subsection shows that allowing larger subsets reduces the number of pool alternatives needed to satisfy the condition \(e\ge K\). This reduces the number of alternatives needed for identification at the cost of observing larger menus.

\begin{corollary}[Menu-Size Tradeoff]\label{cor:tradeoff}
Let \(2\le r\le q\) and \(N\ge K+q\), and suppose that
\[
 \sum_{j=2}^r\binom qj\ge K .
\]
If \(\FF\) consists of the empty set, all singletons, and any \(K\) distinct subsets of \([q]\) with at least two and at most \(r\) elements, then the model is identified on \(\DD\) for generic utilities and every strictly positive weight vector.
\end{corollary}

The result follows from Theorem~\ref{thm:identification}. The sum in the corollary is the number of subsets of \([q]\) with at least two and at most \(r\) elements, so \(K\) distinct subsets of this kind exist. The resulting family has \(e=K\) nonsingleton members, and \(N+1\) menus are used for identification. The maximal menu size is at most \(K+r\). As \(r\) increases, larger menus are allowed, and fewer pool alternatives are needed for identification. The number of pool alternatives needed is smallest when \(r=q\).

Consider the case with \(r=q\), and let \(q_K^{\mathrm{all}}\) be the smallest number of pool alternatives for which the number of nonsingleton subsets is at least \(K\). That is,
\[
 q_K^{\mathrm{all}}=\min\{q\ge2:2^q-q-1\ge K\}.
\]
By Corollary~\ref{cor:tradeoff}, the model is generically identified whenever \(N\ge K+q_K^{\mathrm{all}}\). Recall from Corollary~\ref{cor:pairdesign} that the pool size \(q_K\) in the pair design grows in proportion to \(\sqrt K\). In contrast, the pool size \(q_K^{\mathrm{all}}\) grows only logarithmically in \(K\). In particular, we have \(q_K^{\mathrm{all}}\le\lceil\log_2K\rceil+2\). To see this, let \(q=\lceil\log_2K\rceil+2\). Then, \(2^q\ge4K\) and \(q+1\le3K\), and hence \(2^q-q-1\ge K\). An implication of this result is that \(K+\lceil\log_2K\rceil+2\) alternatives suffice for generic identification.

\section{Conclusion}\label{sec:conclusion}

This paper studies the identification of finite mixtures of Luce rules from aggregate choice probabilities on menus. The main result shows that, as long as the number of alternatives is large enough relative to the number of types, the model is identified for generic utilities and every strictly positive weight vector. This result extends the identification results in the prior literature, which mostly consider mixtures of two types, to an arbitrary finite number of types. The proof is constructive and provides a procedure that recovers the utilities and the weights from the data. Since identification uses only a small collection of menus, the result also allows the analyst to predict the aggregate choice probabilities on menus that are not observed.

The paper also provides three additional results. First, I show that the requirement in the main result that the domain contains sufficiently many menus cannot be weakened in general. Second, although the main result takes the number of types as known, I show that this number can be partially inferred from the rank of a matrix of observed choice probabilities. Third, as an application of the main result, I show that the number of alternatives needed for identification exceeds the number of types by an amount that grows at most logarithmically in the number of types.

\section*{AI Disclosure}
AI tools assisted with mathematical exploration, exposition, and computational checks in this research. The author has independently verified all the results in the manuscript.

\bibliographystyle{abbrvnat}
\bibliography{kmnl}
\end{document}